\documentclass[journal]{IEEEtran}

\usepackage[T1]{fontenc}
\usepackage[utf8]{inputenc}
\usepackage{datatool-base} 
\usepackage[english]{babel}
\usepackage[babel]{csquotes}
\usepackage{amssymb,amsthm}
\usepackage{amsfonts,amsmath}
\usepackage{graphicx}
\usepackage{cite}
\usepackage{url}
\usepackage{xcolor}
\usepackage{hyperref}
\usepackage{booktabs}
\usepackage[ruled]{algorithm2e} 
\usepackage[acronym,shortcuts,nomain]{glossaries}   
\setacronymstyle{long-short}
\newacronym{CCDF}{CCDF}{complementary cumulative distribution function}
\newacronym{3GPP}{3GPP}{3rd Generation Partnership Project}
\newacronym{ADC}{ADC}{analog-to-digital converter}
\newacronym{AMAM}{AM/AM}{amplitude-to-amplitude}
\newacronym{AMPM}{AM/PM}{amplitude-to-phase}
\newacronym{CFO}{CFO}{carrier frequency offset}
\newacronym{CFAR}{CFAR}{constant false-alarm rate}
\newacronym{CRB}{CRB}{Cram\'er-Rao bound}
\newacronym{CRLB}{CRLB}{Cram\'er-Rao lower bound}
\newacronym{DCP}{DCP}{double cyclic prefix}
\newacronym{DD}{DD}{delay-Doppler}
\newacronym{DFT}{DFT}{discrete Fourier transform}
\newacronym{FFT}{FFT}{fast Fourier transform}
\newacronym{DPD}{DPD}{digital predistortion}
\newacronym{FD}{FD}{frequency-domain}
\newacronym{FIM}{FIM}{Fisher information matrix}
\newacronym{GLS}{GLS}{generalized least squares}
\newacronym{HWI}{HWI}{hardware impairment}
\newacronym{HI}{HI}{hardware-informed}
\newacronym{HA}{HA}{hardware-agnostic}
\newacronym{IBO}{IBO}{input back-off}
\newacronym{IRR}{IRR}{image rejection ratio}
\newacronym{IQ}{IQ}{in-phase and quadrature}
\newacronym{ISAC}{ISAC}{integrated sensing and communication}
\newacronym{LS}{LS}{least squares}
\newacronym{ML}{ML}{maximum likelihood}
\newacronym{MCRB}{MCRB}{misspecified Cram\'er-Rao bound}
\newacronym{MSE}{MSE}{mean square error}
\newacronym{MIMO}{MIMO}{multiple-input multiple-output}
\newacronym{NESCA}{NESCA}{Newton-based estimation and spectral cancellation algorithm}
\newacronym{OFDM}{OFDM}{orthogonal frequency-division multiplexing}
\newacronym{OTFS}{OTFS}{orthogonal time-frequency space}
\newacronym{PA}{PA}{power amplifier}
\newacronym{PAPR}{PAPR}{peak-to-average power ratio}
\newacronym{PLL}{PLL}{phase-locked loop}
\newacronym{PSD}{PSD}{power spectral density}
\newacronym{QAM}{QAM}{quadrature amplitude modulation}
\newacronym{QPSK}{QPSK}{quadrature phase shift keying}
\newacronym{RF}{RF}{radio frequency}
\newacronym{RHS}{RHS}{right hand side}
\newacronym{RMS}{RMS}{root mean square}
\newacronym{RMSE}{RMSE}{root mean square error}
\newacronym{RRC}{RRC}{root raised cosine}
\newacronym{SDR}{SDR}{signal-to-distortion ratio}
\newacronym{SEFDM}{SEFDM}{spectrally efficient frequency division multiplexing}
\newacronym{SETFS}{SETFS}{spectrally efficient time-frequency space}
\newacronym{SNR}{SNR}{signal-to-noise ratio}
\newacronym{TD}{TD}{time-domain}
\newacronym{TF}{TF}{time-frequency}
\newacronym{TX}{TX}{transmit}
\newacronym{RX}{RX}{receive}
\newacronym{VCO}{VCO}{voltage-controlled oscillator}
\newacronym{PN}{PN}{phase noise}
\newacronym{FOM}{FOM}{figure of merit}
\newacronym{CP}{CP}{cyclic prefix}
\newacronym{CPE}{CPE}{common phase error}
\newacronym{2D}{2D}{two-dimensional}
\newacronym{TO}{TO}{timing offset}
\newacronym{PSK}{PSK}{phase shift keying}
\newacronym{TV}{TV}{time-varying}
\newacronym{WL}{WL}{widely-linear}
\newacronym{LO}{LO}{local oscillator}
\newacronym{iid}{i.i.d.}{independent and identically distributed}

\glsdisablehyper         

\newcommand{\bTD}{\beta^{(\mathrm{TD})}}
\newcommand{\bFD}{\beta^{(\mathrm{FD})}}
\newcommand{\Tp}{{T^{\prime}}}

\begin{document}

\title{Impairment-Aware Sensing in SETFS: Bounds, Hardware-Informed Estimation and Hardware Reuse}
\author{Michele~Mirabella$^\ast$,~\IEEEmembership{Member,~IEEE}, Pasquale~Di~Viesti$^{\ddagger}$,~\IEEEmembership{Member,~IEEE}, Christos~Masouros$^{\dagger}$,~\IEEEmembership{Fellow,~IEEE} and Giorgio~M.~Vitetta$^\ast$,~\IEEEmembership{Senior~Member,~IEEE} \thanks{
$^\ast$University of Modena and Reggio Emilia, Dept. of Engineering ``Enzo Ferrari'', Via P. Vivarelli 10/1, 41125 Modena (Italy) and with Consorzio Nazionale Interuniversitario per le Telecomunicazioni (CNIT), Parma, Italy; $^{\ddagger}$University of Bologna - DEI ``Guglielmo Marconi'', Italy;
$^{\dagger}$University College London (UCL), U.K.,
email: michele.mirabella@unimore.it, pasquale.diviesti@unibo.it, c.masouros@ucl.ac.uk, giorgio.vitetta@unimore.it.}}
\maketitle

\begin{abstract}
This manuscript investigates the sensing performance of single-antenna transceivers employing spectrally efficient time-frequency space (SETFS) modulation in the presence of hardware impairments. A hardware-informed (HI) model of the received signal is derived, showing that the element-wise time-frequency model commonly adopted for delay-Doppler waveforms generates an error floor; then, power amplifier nonlinearity, IQ imbalance, phase noise and carrier frequency offset are embedded in this model, and their impact is quantified through the Cram\'er-Rao bound (CRB) and the misspecified CRB. Our models are exploited to devise a unified HI estimator and two hardware reuse strategies; the former is based on variable projection, whereas the latter exploit the observation receiver of digital predistortion and the direct path of bistatic links. In addition, a pilot design with an approximately constant envelope is developed. Our numerical results show that: a) hardware-agnostic estimators, based on time-frequency models or neglecting hardware impairments, exhibit an error floor, accurately predicted by the misspecified CRB; b) the proposed HI estimators approach the CRB at a comparable cost per iteration, improving ranging accuracy from the centimeter to the millimeter level at high signal-to-noise ratios; c) the proposed pilot reduces the peak-to-average power ratio from $12.4$ to $3.9$ dB and the error floor due to the power amplifier by up to one order of magnitude. Therefore, impairment-aware processing and hardware reuse allow SETFS to retain its spectral efficiency advantage over orthogonal time frequency space modulation without sacrificing sensing accuracy.
\end{abstract}
\glsresetall


\section{Introduction}\label{sec:intro}
%
\Ac{ISAC} is a key technology for sixth-generation wireless networks, since it allows the same spectrum, hardware and waveforms to be exploited for data transmission and radar sensing \cite{liu_integrated_2022}. In this context, \ac{DD} waveforms, such as \ac{OTFS} \cite{hadani_orthogonal_2017}, are attractive, since their \ac{DD} representation directly reflects the delays and Doppler shifts of the targets \cite{gaudio_effectiveness_2020}. However, \acp{HWI} generate a distortion correlated with useful echoes; this results in an error floor that cannot be reduced by increasing the transmitted power or the observation interval.

\Ac{SETFS} modulation generalizes \ac{OTFS} with a \ac{DCP} by compressing the \ac{TF} lattice in both time and frequency, thus breaking its orthogonality, so that faster-than-Nyquist signaling is accomplished in the \ac{DD} domain \cite{mirabella_use_2024,mirabella_novel_2025}. Its sensing capabilities have been investigated in \cite{mirabella_spectrally_2026}, where a low-complexity estimator, called \ac{NESCA}, has been developed on the basis of an element-wise \ac{TF} model of the received signal. Since the transforms of \ac{SETFS} are not unitary, the statistics of its transmitted signal and noise differ from those of \ac{OTFS}; therefore, its sensitivity to \acp{HWI} cannot be inferred from the results available for orthogonal waveforms.

The impact of \acp{HWI} on \ac{ISAC} has been investigated mainly for \ac{OFDM}; more specifically, monostatic sensing in the presence of \ac{PN} has been analyzed in \cite{keskin_monostatic_2023}, the direct path has been exploited to compensate the timing and frequency offsets of asynchronous bistatic links in \cite{ni_uplink_2021}, and \ac{PA} nonlinearity has been considered in \cite{akca_isac_pa_2024,salman_hwi_precoding_2025} (in the last reference, for distortion-aware precoding). As far as \ac{DD} waveforms are concerned, the impact of \ac{IQ} imbalance on \ac{OTFS} communications has been assessed in \cite{tusha_performance_2021}, and the sensing performance of random \ac{ISAC} signals has been analyzed in \cite{lu_random_2024,liu_ofdm_sidelobe_2024}. However, no \ac{HI} analysis of the sensing performance of non-orthogonal \ac{DD} waveforms affected by \acp{HWI} is available, and, to the best of our knowledge, the hardware of \ac{ISAC} transceivers has never been exploited to improve sensing accuracy.

In this manuscript, we address these issues in the context of single-antenna \ac{SETFS} transceivers. The main contributions are summarized as follows:

1) A \ac{HI} model of the output of the \ac{RX} filter bank of \ac{SETFS}, accounting for the actual \ac{TX} and \ac{RX} waveforms and embedding \ac{PA} nonlinearity, \ac{PN}, \ac{IQ} imbalance and \ac{CFO}, is derived; it shows that the element-wise \ac{TF} model adopted in \cite{mirabella_spectrally_2026} is a zero-order approximation, so that any \emph{\ac{HA}} estimator, i.e., any estimator relying on it or neglecting the \acp{HWI}, exhibits an error floor.

2) The fundamental limits of delay and Doppler estimation are assessed through: a) the \ac{CRB} of the \ac{HI} model, which accounts for the correlation of the noise at the output of the filter bank; b) the \ac{MCRB} of \ac{HA} estimators; c) a \ac{CRB} modeling \ac{PN} as an improper Gaussian disturbance. Moreover, the \ac{PAPR} of \ac{SETFS} and the resulting \ac{PA} distortion are analyzed by modeling the transmitted signal as a Gaussian process, whose \ac{TV} mean power is evaluated in closed form.

3) The \ac{HI} models of \ac{SETFS} are presented in a unified form, on which an \ac{HI} estimator based on variable projection \cite{golub_differentiation_1973} is directly developed; its \ac{LS}, \ac{GLS}, \ac{WL} and \ac{PN}-aware versions are obtained by selecting the model matrix and the noise covariance of this form. Moreover, two hardware reuse strategies are adapted to it, namely the exploitation of the \ac{DPD} observation receiver for sensing and the direct-path referencing adopted in \ac{OFDM}-based bistatic links \cite{ni_uplink_2021}, combined with a \ac{CPE} compensation.

4) A pilot design providing a reference matrix with almost constant magnitude and a transmitted signal with almost constant envelope is proposed; it removes the \ac{PAPR} penalty of \ac{SETFS} in single-antenna transmitters.

The remainder of this manuscript is organized as follows. Sections \ref{sec:model}--\ref{sec:precoding} present the signal and system models, fundamental limits, \ac{HI} estimators and proposed pilot design. Section \ref{sec:results} discusses the numerical results, and Section \ref{sec:conclusions} concludes the manuscript.

\emph{Notations}: Bold lowercase (uppercase) letters denote vectors (matrices); $(\cdot)^T$, $(\cdot)^H$ and $(\cdot)^{\ast}$ denote transposition, conjugate transposition and conjugation, respectively; $\odot$ and $\oslash$ denote the element-wise (Hadamard) product and division, respectively; $\mathrm{vec}(\cdot)$ stacks the columns of its matrix argument; $\mathrm{diag}(\mathbf{x})$ is the diagonal matrix whose diagonal is $\mathbf{x}$; $\mathbf{I}_X$ is the $X\times X$ identity matrix; $\otimes$ denotes the Kronecker product; $\lceil x\rceil$ is the smallest integer not smaller than $x$; $\Pr\{\cdot\}$ denotes probability; $\|\cdot\|$ and $\|\cdot\|_{\mathrm{F}}$ denote the Euclidean and Frobenius norms, respectively; $\Re\{\cdot\}$ and $\mathrm{E}\{\cdot\}$ denote the real part and the expectation, respectively; $\mathbf{A}\succeq\mathbf{B}$ means that $\mathbf{A}-\mathbf{B}$ is positive semidefinite.

\section{Signal and System Models for SETFS}\label{sec:model}
\begin{figure}
\centering
\includegraphics[width=0.9\columnwidth]{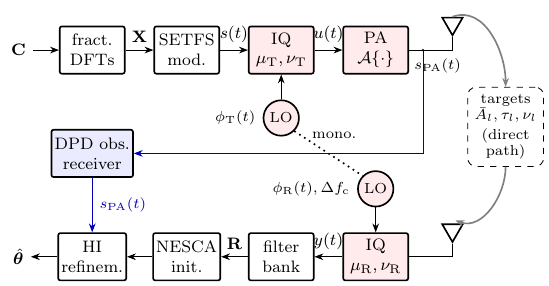}
\caption{Block diagram of the considered \ac{SETFS} \ac{ISAC} transceiver; the blocks affected by \acp{HWI} are shaded in red, whereas the \ac{DPD} observation receiver exploited for hardware reuse is shaded in blue. In a monostatic system, the \ac{TX} and \ac{RX} share the same local oscillator.}
\label{fig:block}
\end{figure}

In this section, the models of the transmitted and received signals are developed for the single-antenna \ac{SETFS} \ac{ISAC} transceiver illustrated in Fig. \ref{fig:block}, in Subsecs.\ \ref{sec:model_tx} and \ref{sec:model_exact}, respectively. In our derivations, the presence of the \acp{HWI} described in Subsec. \ref{sec:model_hwi} is accounted for.

\subsection{Transmitted \texorpdfstring{\acs{SETFS}}{SETFS} signal}\label{sec:model_tx}
The complex envelope of a \ac{SETFS} symbol conveying the $M\times N$ \ac{DD} matrix $\mathbf{C} \triangleq [c_{m,n}]$ of pilot or information symbols ($M$ being even) can be expressed as (see \cite[Eqs. (2)-(3)]{mirabella_spectrally_2026})
\begin{equation}
    s(t;\mathbf{C}) = \sum_{k\in\mathcal{K}_{\mathrm{e}}}\sum_{i\in\mathcal{I}_{\mathrm{e}}} x_{k,i}\, p(t-i\Tp)\exp\bigl(j2\pi f_k (t-i\Tp)\bigr) \text{,}
    \label{eq:s_t}
\end{equation}
where $x_{k,i}$ is the $(k,i)$th element of the cyclically extended version of the \ac{TF} matrix
\begin{equation}
    \mathbf{X} = \mathbf{F}_{M,\bFD}\,\mathbf{C}\,\mathbf{F}_{N,\bTD}^H \text{,}
    \label{eq:X}
\end{equation}
$\mathbf{F}_{X,\beta}$ is the $X\times X$ fractional \ac{DFT} matrix with compression factor $\beta$, whose $(m,n)$th element is $\exp(-j2\pi mn\beta/X)/\sqrt{X}$ (with $m,n = 0, 1, \ldots, X-1$), $\bFD \in (0,1]$ and $\bTD \in (0,1]$ are the compression factors in the \ac{FD} and in the \ac{TD}, respectively (in the following, the case $\bFD = \bTD \triangleq \beta$ is often considered), $f_k \triangleq (k-M/2)F$ is the center frequency of the $k$th subband, $F \triangleq \bTD/T_{\mathrm{s}}$ and $\Tp \triangleq T_{\mathrm{s}}/\bTD = 1/F$ are the frequency and time spacings of the \ac{TF} lattice, $T_{\mathrm{s}}$ is the symbol interval of the uncompressed lattice (i.e., for $\bTD = \bFD = 1$, which results in \ac{OTFS}), and $\mathcal{K}_{\mathrm{e}} \triangleq \{-M_{\mathrm{cp}}, \ldots, M-1+M_{\mathrm{po}}\}$ and $\mathcal{I}_{\mathrm{e}} \triangleq \{-N_{\mathrm{cp}}, \ldots, N-1\}$ are the index sets including the \ac{FD} \ac{CP} and postfix (consisting of $M_{\mathrm{cp}}$ and $M_{\mathrm{po}}$ subbands, respectively) and the \ac{TD} \ac{CP} (consisting of $N_{\mathrm{cp}}$ intervals of duration $\Tp$), respectively. Moreover, $p(t)$ is a unit-energy \ac{RRC} pulse with roll-off factor $\alpha$, truncated to the interval $[-L_{\mathrm{p}}T_{\mathrm{s}}, L_{\mathrm{p}}T_{\mathrm{s}}]$ through a raised-cosine taper of duration $L_{\mathrm{t}}T_{\mathrm{s}}$. In addition, $c_{m,n}$ is the symbol transmitted on the $(m,n)$th \ac{DD} bin\footnote{The elements of $\mathbf{C}$ associated with the $N_{\mathrm{z}}$ suppressed carriers (see \cite{mirabella_spectrally_2026}) are set to zero; the set of the remaining (i.e., \emph{active}) \ac{DD} bins is denoted $\mathcal{D}_{\mathrm{a}}$, and its cardinality is $N_{\mathrm{u}} = (M-N_{\mathrm{z}})N$.}. The smooth truncation of $p(t)$ strongly suppresses spectral leakage, so that the model developed in Subsec. \ref{sec:model_exact} can be deemed exact up to numerical accuracy.

\subsection{Hardware impairment models}\label{sec:model_hwi}
We assume that the transmitted signal is affected by \ac{IQ} imbalance, \ac{PA} nonlinearity and \ac{PN}. For this reason, the signal radiated by the \ac{TX} antenna can be expressed as
\begin{equation}
    s_{\mathrm{PA}}(t) = \mathcal{A}\left(\mu_{\mathrm{T}}\, s(t) + \nu_{\mathrm{T}}\, s^{\ast}(t) \right)\, \exp(j\phi_{\mathrm{T}}(t)) \text{,}
    \label{eq:s_pa}
\end{equation}
where $s(t)$ is a shorthand notation for $s(t;\mathbf{C})$ \eqref{eq:s_t}, $\mathcal{A}(\cdot)$ is an operator that describes the memoryless \ac{AMAM} and \ac{AMPM} characteristics of the \ac{PA} (e.g., the model employed in \cite{rapp_effects_1991}), $\mu_{\mathrm{T}} \triangleq (1+g_{\mathrm{T}}\exp(-j\varphi_{\mathrm{T}}))/2$ and $\nu_{\mathrm{T}} \triangleq (1-g_{\mathrm{T}}\exp(j\varphi_{\mathrm{T}}))/2$ are parameters that describe the effect of the gain imbalance $g_{\mathrm{T}}$ and phase imbalance $\varphi_{\mathrm{T}}$ of the \ac{IQ} modulator, and $\phi_{\mathrm{T}}(t)$ is the \ac{PN} of the \ac{TX} \ac{LO}. According to the Bussgang theorem \cite{bussgang_crosscorrelation_1952}, the amplifier output can be decomposed as
\begin{equation}
    \mathcal{A}\left(u(t)\right) = \kappa_{\mathrm{B}}\, u(t) + d(t) \text{,}
    \label{eq:bussgang}
\end{equation}
where $u(t) \triangleq \mu_{\mathrm{T}}\, s(t) + \nu_{\mathrm{T}}\, s^{\ast}(t)$ is the input of the \ac{PA} (see \eqref{eq:s_pa}), $\kappa_{\mathrm{B}}\triangleq \mathrm{E}\{\mathcal{A}(u(t))\,u^{\ast}(t)\}/\mathrm{E}\{|u(t)|^2\}$ is the Bussgang gain and $d(t)$ is a distortion term uncorrelated with $u(t)$. The \ac{SDR} and the \ac{IBO} of the \ac{PA} are defined as
\begin{equation}
    \mathrm{SDR} \triangleq \frac{|\kappa_{\mathrm{B}}|^2\,\mathrm{E}\{|u(t)|^2\}}{\mathrm{E}\{|d(t)|^2\}} \quad \text{and} \quad \mathrm{IBO} \triangleq \frac{A_{\mathrm{sat}}^2}{\mathrm{E}\{|u(t)|^2\}} \text{,}
    \label{eq:sdr_ibo}
\end{equation}
respectively\footnote{In principle, these expectations refer to the continuous-time signal $u(t)$; in practice, they are evaluated on its samples, acquired at a rate much larger than its bandwidth (see Table \ref{tab:par}).}; here, $A_{\mathrm{sat}}$ is the input saturation amplitude characterizing $\mathcal{A}(\cdot)$. Note that the \ac{SDR} depends on the \ac{IBO} and on the \ac{PAPR} of $u(t)$, i.e., on the ratio between its peak power and its mean power over the symbol interval.

The \ac{PN} $\phi_{\mathrm{T}}(t)$ is modeled as a zero-mean stationary Gaussian process, whose \ac{PSD} is (see the model proposed in \cite[Sec. 6.1.11.2]{3gpp_tr38803} for phase-locked \acp{LO})
\begin{equation}
    S_{\phi}(f) = \begin{cases} S_{\mathrm{REF}}(f) + S_{\mathrm{PLL}}(f), & |f| \leq B_{\mathrm{L}} \\ S_{\mathrm{VCO},2}(f) + S_{\mathrm{VCO},3}(f), & |f| > B_{\mathrm{L}} \end{cases} \text{,}
    \label{eq:pn_psd}
\end{equation}
where $B_{\mathrm{L}}$ is the \ac{PLL} loop bandwidth, and $S_{\mathrm{REF}}(f)$, $S_{\mathrm{PLL}}(f)$, $S_{\mathrm{VCO},2}(f)$ and $S_{\mathrm{VCO},3}(f)$ are the contributions of the reference clock, the \ac{PLL} and the $1/f^2$ and $1/f^3$ regions of the \ac{VCO}, respectively; each of them is proportional to $f_{\mathrm{c}}^2$, $f_{\mathrm{c}}$ being the carrier frequency (the expressions of these contributions are provided in Appendix \ref{app:deriv}).

At the \ac{RX} side, the received signal is affected by the \ac{PN} $\phi_{\mathrm{R}}(t)$ of the \ac{RX} \ac{LO}, by the \ac{CFO} $\Delta f_{\mathrm{c}}$ between the \ac{TX} and \ac{RX} \acp{LO} and by the \ac{IQ} imbalance of the \ac{RX} demodulator; therefore, the signal feeding the filter bank is (see Fig. \ref{fig:block})
\begin{equation}
    y(t) = \mu_{\mathrm{R}}\, z(t) + \nu_{\mathrm{R}}\, z^{\ast}(t) \text{,}
    \label{eq:y_rx}
\end{equation}
where
\begin{multline}
    z(t) \triangleq \exp\bigl(j(2\pi\Delta f_{\mathrm{c}} t-\phi_{\mathrm{R}}(t))\bigr) \\
    \cdot\sum_{l=0}^{L-1}\bar{A}_l\, s_{\mathrm{PA}}(t-\tau_l)\,\exp(j2\pi\nu_l t) + w(t) \text{;}
    \label{eq:z_rx}
\end{multline}
here, $\bar{A}_l$, $\tau_l$ and $\nu_l$ are the complex gain, the delay and the Doppler shift of the $l$th path ($l=0,\ldots,L-1$, with $L$ denoting the overall number of paths), $w(t)$ is circularly-symmetric complex additive white Gaussian noise with two-sided \ac{PSD} $N_0$, and $\mu_{\mathrm{R}}$ and $\nu_{\mathrm{R}}$ are defined as $\mu_{\mathrm{T}}$ and $\nu_{\mathrm{T}}$, respectively, but refer to the gain and phase imbalances of the \ac{RX} demodulator, whose quality is quantified by its \ac{IRR} $\mathrm{IRR} \triangleq |\mu_{\mathrm{R}}|^2/|\nu_{\mathrm{R}}|^2$ \cite{anttila_circularity_2008}. In a \emph{monostatic} system, the \ac{TX} and the \ac{RX} share the same \ac{LO}, so that $\phi_{\mathrm{R}}(t) = \phi_{\mathrm{T}}(t)$ and $\Delta f_{\mathrm{c}} = 0$; in a \emph{bistatic system}, instead, $\phi_{\mathrm{R}}(t)$ and $\phi_{\mathrm{T}}(t)$ are statistically independent, $\Delta f_{\mathrm{c}} \neq 0$ and a \ac{TO}, common to all the paths, affects their delays.

\subsection{Hardware-informed model of the received signal}\label{sec:model_exact}
In the absence of \acp{HWI}, the complex baseband signal at the input of the \ac{RX} filter bank described in \cite{mirabella_spectrally_2026} is the output of a multipath channel (characterized by $L$ paths, associated with $L$ distinct point targets) fed by $s(t;\mathbf{C})$ \eqref{eq:s_t}, i.e., $y(t) = \sum_{l=0}^{L-1}\bar{A}_l\, s(t-\tau_l;\mathbf{C})\exp(j2\pi\nu_l t) + w(t)$ (see \eqref{eq:y_rx} and \eqref{eq:z_rx} with $\mu_{\mathrm{R}} = 1$, $\nu_{\mathrm{R}} = 0$, $\Delta f_{\mathrm{c}} = 0$, $\phi_{\mathrm{R}}(t) = 0$ and $s_{\mathrm{PA}}(t) = s(t;\mathbf{C})$). The $\tilde{k}$th filter of this bank is matched to the waveform $p(t)\exp(j2\pi f_{\tilde{k}}t)$; its output, sampled at the instant $\tau_{\mathrm{r}} + \tilde{n}\Tp$ (the time origin being the center of the pulse associated with $i = 0$ in \eqref{eq:s_t}), is
\begin{equation}
    r[\tilde{k},\tilde{n}] \triangleq \int_{-\infty}^{+\infty} y(t)\, p^{\ast}(t-t_{\tilde{n}})\exp\bigl(-j2\pi f_{\tilde{k}}(t-t_{\tilde{n}})\bigr)\, dt \text{,}
    \label{eq:fb}
\end{equation}
where $t_{\tilde{n}} \triangleq \tau_{\mathrm{r}} + \tilde{n}\Tp$, $\tilde{k} = 0, 1, \ldots, M-1$ and $\tilde{n} = 0, 1, \ldots, N-1$. Substituting \eqref{eq:s_t} in the expression of $y(t)$ and the resulting expression in \eqref{eq:fb}, and exchanging the order of the sums and of the integral, it is easily shown that
\begin{equation}
    r[\tilde{k},\tilde{n}] = \sum_{l=0}^{L-1} A_l\, \xi_{\tilde{k},\tilde{n}}(\mathbf{X};\tau_l-\tau_{\mathrm{r}},\nu_l) + w[\tilde{k},\tilde{n}] \text{,}
    \label{eq:r_exact}
\end{equation}
where $A_l \triangleq \bar{A}_l\exp(j2\pi\nu_l\tau_{\mathrm{r}})$ is the complex amplitude associated with the $l$th target, $\tau_l$ and $\nu_l$ are its delay and Doppler shift, $\tau_{\mathrm{r}}$ is the sampling offset and $w[\tilde{k},\tilde{n}]$ is the noise contribution (i.e., the response of the filter bank \eqref{eq:fb} to $w(t)$). Moreover,
\begin{multline}
    \xi_{\tilde{k},\tilde{n}}(\mathbf{X};\tau,\nu) \triangleq \exp(j2\pi\nu\tilde{n}\Tp)\sum_{k\in\mathcal{K}_{\mathrm{e}}}\sum_{i\in\mathcal{I}_{\mathrm{e}}} x_{k,i} \\
    \cdot\exp(-j2\pi f_k \Delta_{i,\tilde{n}}(\tau))\, \chi_p\bigl(\Delta_{i,\tilde{n}}(\tau),\,(k-\tilde{k})F+\nu\bigr)
    \label{eq:xi}
\end{multline}
is the noiseless response of the filter bank to a single path (i.e., to a single target) with unit amplitude, delay $\tau_{\mathrm{r}}+\tau$ and Doppler shift $\nu$\footnote{Note that: a) for any $(\tau,\nu)$, $\xi_{\tilde{k},\tilde{n}}(\mathbf{X};\tau,\nu)$ \eqref{eq:xi} can be computed at the \ac{RX} side, since $\mathbf{X}$ is known; b) the phase factor $\exp(j2\pi\nu\tau_{\mathrm{r}})$ is absorbed in the target amplitude (see the definition of $A_l$ given above)}; here, $\Delta_{i,\tilde{n}}(\tau) \triangleq (i-\tilde{n})\Tp + \tau$ and
\begin{equation}
    \chi_p(\Delta,\varphi) \triangleq \int_{-\infty}^{+\infty} p(u-\Delta)\,p^{\ast}(u)\,\exp(j2\pi\varphi u)\,du
    \label{eq:chi}
\end{equation}
is the \emph{cross-ambiguity function} of the pulse $p(t)$.

It is worth noting that:

1) Since $F\Tp = 1$ and $M$ is even, $f_k(i-\tilde{n})\Tp$ is an integer, so that $\exp(-j2\pi f_k\Delta_{i,\tilde{n}}(\tau)) = \exp(-j2\pi f_k\tau)$; consequently, \eqref{eq:xi} can be rewritten as
\begin{equation}
    \xi_{\tilde{k},\tilde{n}}(\mathbf{X};\tau,\nu) = b_{\tilde{k},\tilde{n}}(\tau,\nu)\sum_{m}\sum_{q} g_{\tau,\nu}[m,q]\, x_{\tilde{k}+m,\tilde{n}+q} \text{,}
    \label{eq:xi_conv}
\end{equation}
where $b_{\tilde{k},\tilde{n}}(\tau,\nu) \triangleq \exp(-j2\pi f_{\tilde{k}}\tau)\exp(j2\pi\nu\tilde{n}\Tp)$ and
\begin{equation}
    g_{\tau,\nu}[m,q] \triangleq \exp(-j2\pi mF\tau)\,\chi_p(q\Tp+\tau,\,mF+\nu) \text{.}
    \label{eq:g_kernel}
\end{equation}
Therefore, the single target response $\xi_{\tilde{k},\tilde{n}}(\mathbf{X};\tau,\nu)$ can be expressed as the product between the \ac{TF} phase ramp $b_{\tilde{k},\tilde{n}}(\tau,\nu)$ and the \ac{2D} convolution of the (extended) matrix $\mathbf{X}$ with the \emph{kernel} $g_{\tau,\nu}[m,q]$, which describes the inter-carrier ($m\neq 0$) and inter-symbol ($q\neq 0$) contributions. 

2) The element-wise \ac{TF} model originally adopted in \cite{mirabella_spectrally_2026}, i.e.,
\begin{equation}
    \mathbf{R} = \mathbf{H}\odot\mathbf{T}(\mathbf{C}) + \mathbf{W} \text{,}
    \label{eq:tf_model}
\end{equation}
where $\mathbf{R} \triangleq [r[\tilde{k},\tilde{n}]]$ and $\mathbf{W} \triangleq [w[\tilde{k},\tilde{n}]]$ are $M\times N$ matrices, $\mathbf{H}\triangleq [h[\tilde{k},\tilde{n}]]$ is the $M\times N$ matrix whose $(\tilde{k},\tilde{n})$th element is
\begin{equation}
    h[\tilde{k},\tilde{n}] \triangleq \sum_{l=0}^{L-1} A_l \exp(-j2\pi\tilde{k}f_{\tau,l})\exp(j2\pi\tilde{n}f_{\nu,l}) \text{,}
    \label{eq:h_tf}
\end{equation}
with
\begin{equation}
    f_{\tau,l} \triangleq (\tau_l-\tau_{\mathrm{r}})/\Tp \quad \text{and} \quad f_{\nu,l} \triangleq \nu_l\Tp
    \label{eq:norm_par}
\end{equation}
denoting the normalized delay and Doppler shift of the $l$th target, and $\mathbf{T}(\mathbf{C}) \triangleq [\xi_{\tilde{k},\tilde{n}}(\mathbf{X};0,0)]$ is the $M\times N$ reference matrix of the pilot, can be derived from \eqref{eq:r_exact}-\eqref{eq:chi} if the dependence of the shape of the kernel on $(\tau,\nu)$ is neglected, i.e., if $g_{\tau,\nu}[m,q] \cong c(\tau,\nu)\,g_{0,0}[m,q]$, where $c(\tau,\nu)$ is a complex factor absorbed in the target amplitude. This is an approximation, since the inter-carrier and inter-symbol contributions depend on the normalized delay and Doppler shift of each path (see \cite[Eq. (106)]{mirabella_use_2024}) and are replaced by path-independent coefficients in \cite[Eq. (122)]{mirabella_use_2024}. As shown in Appendix \ref{app:deriv}, the energy of the resulting mismatch grows quadratically with $\tau/T_{\mathrm{s}}$ and $\nu T_{\mathrm{s}}$ for small values of these quantities. Consequently, path estimators based on \eqref{eq:tf_model} are generally biased and exhibit an error floor at high \ac{SNR} values, even in the absence of \acp{HWI}; this floor can be avoided by adopting the \ac{HI} estimators described in Subsec. \ref{sec:est_wave}.

3) Since the bandwidth of $p(t)$ is smaller than $2F$, $g_{\tau,\nu}[m,q]$ \eqref{eq:g_kernel} is non-negligible for $|m|\le 1$ and $|q|\le Q_{\mathrm{p}} \triangleq \lceil 2L_{\mathrm{p}}T_{\mathrm{s}}/\Tp\rceil$ only; consequently, the evaluation of each of the $MN$ elements of $\{\xi_{\tilde{k},\tilde{n}}\}$ \eqref{eq:xi} requires $3(2Q_{\mathrm{p}}+1)$ complex multiplications (see \eqref{eq:xi_conv}); this result also holds for the derivatives of $\{\xi_{\tilde{k},\tilde{n}}\}$ with respect to $\tau$ and $\nu$.

4) In the presence of \ac{IQ} imbalance, the conjugate signal $s^{\ast}(t;\mathbf{C})$ is still a \ac{SETFS} signal, whose $k$th subband carries the conjugate of the symbols transmitted on the $(M-k)$th subband (note that $f_{M-k} = -f_k$); therefore, its contribution can be expressed through \eqref{eq:xi} by replacing $\mathbf{X}$ with the matrix $\breve{\mathbf{X}}$, whose $(k,i)$th element is $\breve{x}_{k,i} = x^{\ast}_{M-k,i}$ if $M-k\in\mathcal{K}_{\mathrm{e}}$ and $\breve{x}_{k,i} = 0$ otherwise.

If the \ac{IQ} imbalance and \ac{PA} nonlinearity described in Subsec. \ref{sec:model_hwi} are accounted for (but \ac{PN} is neglected\footnote{The multiplicative disturbance due to \ac{PN} is analyzed in Subsec. \ref{sec:limits_pn}.}) and the decomposition \eqref{eq:bussgang} is exploited, it is not difficult to show that the model \eqref{eq:r_exact} is replaced by 
\begin{multline}
    r[\tilde{k},\tilde{n}] = \sum_{l=0}^{L-1}\Bigl(A_l\, \xi_{\tilde{k},\tilde{n}}(\mathbf{X};\tau^{\prime}_l,\nu^{\prime}_l) + A^{(\mathrm{T})}_l\, \xi_{\tilde{k},\tilde{n}}(\breve{\mathbf{X}};\tau^{\prime}_l,\nu^{\prime}_l) \\
    + A^{(\mathrm{R})}_l\, \xi_{\tilde{k},\tilde{n}}(\breve{\mathbf{X}};\tau^{\prime}_l,-\nu^{\prime}_l) + A^{(\mathrm{d})}_l\, \delta_{\tilde{k},\tilde{n}}(\tau^{\prime}_l,\nu^{\prime}_l)\Bigr) + w[\tilde{k},\tilde{n}] \text{,}
    \label{eq:r_hwi}
\end{multline}
where $\tau^{\prime}_l \triangleq \tau_l-\tau_{\mathrm{r}}$, $\nu^{\prime}_l \triangleq \nu_l+\Delta f_{\mathrm{c}}$, $A_l \triangleq \mu_{\mathrm{R}}\kappa_{\mathrm{B}}\mu_{\mathrm{T}}\bar{A}_l$, $A^{(\mathrm{T})}_l \triangleq \mu_{\mathrm{R}}\kappa_{\mathrm{B}}\nu_{\mathrm{T}}\bar{A}_l$, $A^{(\mathrm{R})}_l \triangleq \nu_{\mathrm{R}}(\kappa_{\mathrm{B}}\mu_{\mathrm{T}}\bar{A}_l)^{\ast}$, $A^{(\mathrm{d})}_l \triangleq \mu_{\mathrm{R}}\bar{A}_l$ (each of these amplitudes also includes a phase factor of the same type as that appearing in the definition of $A_l$ given after \eqref{eq:r_exact}) and $\delta_{\tilde{k},\tilde{n}}(\tau,\nu)$ is the response of the filter bank to the signal $d(t-\tau)\exp(j2\pi\nu t)$; the image of the \ac{TX} image and that of the distortion, being proportional to $\nu_{\mathrm{T}}\nu_{\mathrm{R}}$ and $\nu_{\mathrm{R}}$, respectively, have been neglected. Note that:

1) The distortion term $\delta_{\tilde{k},\tilde{n}}(\cdot,\cdot)$ appearing in the \ac{RHS} of \eqref{eq:r_hwi} is a deterministic, but unknown, function of $\mathbf{C}$, since it depends on the characteristic $\mathcal{A}(\cdot)$ of \ac{PA}; an estimator that neglects it suffers from the error floor analyzed in Subsec. \ref{sec:limits_mcrb}, unless the amplifier output is observed (see Subsec. \ref{sec:est_reuse}).

2) In a bistatic system, the \ac{CFO} $\Delta f_{\mathrm{c}}$ and the \ac{TO} are common to all the paths; therefore, the delays and Doppler shifts of the targets can only be estimated with reference to those of a reference path (e.g., the direct path). Similarly, the phase offset between the \ac{TX} and \ac{RX} \acp{LO} makes the absolute phases of the parameters $\{A_l\}$ unobservable. This does not affect our estimators, that treat $\{A_l\}$ as nuisance parameters; however, coherent processing across multiple frames requires tracking this offset.

\section{Fundamental Limits}\label{sec:limits}
In this section, some fundamental limits of the estimation of target delays and Doppler shifts appearing in the \ac{RX} signal models illustrated in Sec.\ \ref{sec:model} are analyzed. More specifically, the \ac{CRB} referring to the \ac{HI} model \eqref{eq:r_exact} is derived in Subsec. \ref{sec:limits_crb}, the \ac{PAPR} of \ac{SETFS} and the resulting \ac{PA} distortion are discussed in Subsec. \ref{sec:limits_papr}, the \ac{MCRB} of \ac{HA} estimators is evaluated in Subsec. \ref{sec:limits_mcrb} and, finally, a bound accounting for \ac{PN} is developed in Subsec. \ref{sec:limits_pn}.

\subsection{Cram\'er-Rao bound for the hardware-informed model}\label{sec:limits_crb}
In this subsection, the derivation of the \ac{CRB} for the joint estimation of the delays and Doppler shifts of $L$ targets is sketched; in doing so, we adopt the \ac{HI} model \eqref{eq:r_exact}, which is rewritten in vector form as
\begin{equation}
    \mathbf{r} \triangleq \mathrm{vec}(\mathbf{R}) = \boldsymbol{\Xi}(\boldsymbol{\theta})\,\mathbf{a} + \mathbf{w} \text{;}
    \label{eq:r_vec}
\end{equation}
here, $\mathbf{a} \triangleq [A_0, A_1, \ldots, A_{L-1}]^T$, $\mathbf{w} \triangleq \mathrm{vec}([w[\tilde{k},\tilde{n}]])$,
\begin{equation}
    \boldsymbol{\Xi}(\boldsymbol{\theta}) \triangleq \bigl[\boldsymbol{\xi}(f_{\tau,0},f_{\nu,0}), \boldsymbol{\xi}(f_{\tau,1},f_{\nu,1}), \ldots, \boldsymbol{\xi}(f_{\tau,L-1},f_{\nu,L-1})\bigr]
    \label{eq:Xi}
\end{equation}
is an $(MN)\times L$ matrix, whose $l$th column $\boldsymbol{\xi}(f_{\tau,l},f_{\nu,l})$ collects the $MN$ elements of $\{\xi_{\tilde{k},\tilde{n}}(\mathbf{X};\tau_l-\tau_{\mathrm{r}},\nu_l)\}$ \eqref{eq:xi} ordered in the same way as $\mathbf{r}$ \eqref{eq:r_vec} (note that $\tau_l-\tau_{\mathrm{r}} = f_{\tau,l}\Tp$ and $\nu_l = f_{\nu,l}/\Tp$), and $\boldsymbol{\theta} \triangleq [\mathbf{f}_\tau^T, \mathbf{f}_\nu^T]^T$, with $\mathbf{f}_\tau \triangleq [f_{\tau,0}, \ldots, f_{\tau,L-1}]^T$ and $\mathbf{f}_\nu \triangleq [f_{\nu,0}, \ldots, f_{\nu,L-1}]^T$ ($f_{\tau,l}$ and $f_{\nu,l}$ are defined in \eqref{eq:norm_par}).
The noise vector $\mathbf{w}$ appearing in \eqref{eq:r_vec} is a zero-mean circularly-symmetric complex Gaussian vector, whose elements have variance $\sigma_w^2$ ($\sigma_w^2 = N_0$, since $p(t)$ has unit energy; see \eqref{eq:fb}) and whose covariance matrix is $\sigma_w^2\boldsymbol{\Sigma}_w$, with $\boldsymbol{\Sigma}_w \triangleq [\rho_{(\tilde{k},\tilde{n}),(\tilde{k}^{\prime},\tilde{n}^{\prime})}]$; here, $\rho_{(\tilde{k},\tilde{n}),(\tilde{k}^{\prime},\tilde{n}^{\prime})}$ denotes the normalized correlation between $w[\tilde{k},\tilde{n}]$ and $w[\tilde{k}^{\prime},\tilde{n}^{\prime}]$, and the rows and columns of $\boldsymbol{\Sigma}_w$ are ordered as the elements of $\mathbf{r}$ (i.e., $\tilde{k}$ is the fastest index). Since $w(t)$ is white, it is not difficult to show from \eqref{eq:fb} that
\begin{equation}
    \rho_{(\tilde{k},\tilde{n}),(\tilde{k}^{\prime},\tilde{n}^{\prime})} = \chi_p\bigl((\tilde{n}-\tilde{n}^{\prime})\Tp,\,(\tilde{k}^{\prime}-\tilde{k})F\bigr) \text{,}
    \label{eq:Sigma_w}
\end{equation}
where the property $F\Tp = 1$ has been exploited (note also that $\chi_p(0,0)=1$, since $p(t)$ has unit energy). The properties of $\boldsymbol{\Sigma}_w$ are discussed in Appendix \ref{app:deriv}; in particular, $\boldsymbol{\Sigma}_w$ differs from the identity matrix even in the case of \ac{OTFS} and is a band matrix.

The \ac{FIM} for the joint estimation of $\boldsymbol{\theta}$ and of the nuisance vector $[\Re\{\mathbf{a}\}^T, \Im\{\mathbf{a}\}^T]^T$ is
\begin{equation}
    \mathbf{J} = 2\,\Re\bigl\{\mathbf{D}^H\boldsymbol{\Sigma}_w^{-1}\mathbf{D}\bigr\}/\sigma_w^2 \text{,}
    \label{eq:FIM}
\end{equation}
where $\mathbf{D} \triangleq [\dot{\boldsymbol{\Xi}}_\tau\boldsymbol{\Lambda}_{\mathbf{a}},\ \dot{\boldsymbol{\Xi}}_\nu\boldsymbol{\Lambda}_{\mathbf{a}},\ \boldsymbol{\Xi},\ j\boldsymbol{\Xi}]$, $\boldsymbol{\Lambda}_{\mathbf{a}} \triangleq \mathrm{diag}(\mathbf{a})$, and $\dot{\boldsymbol{\Xi}}_\tau$ ($\dot{\boldsymbol{\Xi}}_\nu$) is the $(MN)\times L$ matrix whose $l$th column is the derivative of the $l$th column of $\boldsymbol{\Xi}(\boldsymbol{\theta})$ with respect to $f_{\tau,l}$ ($f_{\nu,l}$). Then, the \ac{CRB} on $\boldsymbol{\theta}$ can be expressed in the compact form (e.g., see \cite{stoica_cramer_1998})
\begin{equation}
    \mathrm{CRB}(\boldsymbol{\theta}) = \frac{\sigma_w^2}{2}\Bigl[\Re\bigl\{\mathbf{G}^H\boldsymbol{\Sigma}_w^{-1/2}\,\mathbf{P}^{\perp}\,\boldsymbol{\Sigma}_w^{-1/2}\mathbf{G}\bigr\}\Bigr]^{-1} \text{,}
    \label{eq:CRB}
\end{equation}
where $\mathbf{G} \triangleq [\dot{\boldsymbol{\Xi}}_\tau\boldsymbol{\Lambda}_{\mathbf{a}},\ \dot{\boldsymbol{\Xi}}_\nu\boldsymbol{\Lambda}_{\mathbf{a}}]$ and $\mathbf{P}^{\perp}$ is the orthogonal projector onto the orthogonal complement of the column space of $\boldsymbol{\Sigma}_w^{-1/2}\boldsymbol{\Xi}(\boldsymbol{\theta})$; the \acp{CRB} on the normalized delay and Doppler shift of the $l$th target are the $l$th and the $(L+l)$th diagonal elements of $\mathrm{CRB}(\boldsymbol{\theta})$, respectively, and those on $\tau_l$ and $\nu_l$ are obtained by multiplying them by $\Tp^2$ and $1/\Tp^2$, respectively.

The last result deserves the following comments: 1) The derivatives appearing in $\mathbf{G}$ can be evaluated in closed form from \eqref{eq:xi} (see Appendix \ref{app:deriv}). 2) The \ac{CRB} \eqref{eq:CRB} relies on the assumption that the symbol matrix $\mathbf{C}$ is known (as in a monostatic system, even if $\mathbf{C}$ conveys data symbols); if $\mathbf{C}$ is random (e.g., it conveys data symbols or a pilot randomly generated in each frame), the \ac{CRB} has to be averaged over its distribution. 3) Neglecting noise correlation (i.e., setting $\boldsymbol{\Sigma}_w = \mathbf{I}_{MN}$) leads to an optimistic bound, with a gap increasing as $\bTD$ decreases; an estimator achieving \eqref{eq:CRB} at high \ac{SNR} must operate on the pre-whitened vector $\boldsymbol{\Sigma}_w^{-1/2}\mathbf{r}$ (see Subsec. \ref{sec:est_wave}).

\subsection{\texorpdfstring{\acs{PAPR}}{PAPR} of \texorpdfstring{\acs{SETFS}}{SETFS} and \texorpdfstring{\acs{PA}}{PA} distortion}\label{sec:limits_papr}
The \ac{PAPR} of the \ac{SETFS} signal \eqref{eq:s_t} and, consequently, the distortion introduced by the \ac{PA} at a given \ac{IBO} depend on the adopted compression factors. In Appendix \ref{app:papr}, it is shown that, if the non-zero elements of $\mathbf{C}$ are modeled as \ac{iid} zero-mean random variables with unit average energy (as in the case of data symbols and of pseudo-random pilots): a) the mean power profile $\bar{P}(t) \triangleq \mathrm{E}\{|s(t;\mathbf{C})|^2\}$ of a \ac{SETFS} symbol exhibits a periodic ripple, whose amplitude increases as $\bTD$ and $\bFD$ decrease; b) both the \ac{CCDF} of the \ac{PAPR} and the \ac{SDR} \eqref{eq:sdr_ibo} can be accurately predicted by modeling $s(t;\mathbf{C})$ as a circularly-symmetric Gaussian process with power $\bar{P}(t)$. This model does not apply to the pilot designed in Sec.\ \ref{sec:precoding}.

\subsection{Misspecified Cram\'er-Rao bound of HA estimators}\label{sec:limits_mcrb}
In practice, state-of-the-art estimators accomplish delay and Doppler estimation on the basis of a model that does not account for (some of) the hardware effects affecting the received signal, e.g., the element-wise \ac{TF} model \eqref{eq:tf_model} or the \ac{HI} model \eqref{eq:r_exact}, which neglects the \acp{HWI}. In this subsection, the accuracy achievable through an estimator of this type (i.e., an \ac{HA} estimator) is assessed through the \ac{MCRB} \cite{fortunati_mcrb_2017}; the model mismatch is the difference between the true model \eqref{eq:r_hwi}, which accounts for the \acp{HWI}, and the assumed one, which ignores (some of) them. In this case, we consider the estimate
\begin{equation}
    \hat{\boldsymbol{\eta}} = \arg\min_{\tilde{\boldsymbol{\eta}}}\bigl\|\mathbf{W}^{1/2}\bigl(\mathbf{r}-\bar{\boldsymbol{\mu}}(\tilde{\boldsymbol{\eta}})\bigr)\bigr\|^2 \text{,}
    \label{eq:mest}
\end{equation}
of the parameter vector $\boldsymbol{\eta} \triangleq [\boldsymbol{\theta}^T, \Re\{\mathbf{a}\}^T, \Im\{\mathbf{a}\}^T]^T$; here, $\bar{\boldsymbol{\mu}}(\boldsymbol{\eta}) \triangleq \bar{\boldsymbol{\Xi}}(\boldsymbol{\theta})\mathbf{a}$ denotes the noiseless observation predicted on the basis of the assumed model and $\mathbf{W}$ is a positive definite weighting matrix; in particular, $\mathbf{W} = \mathbf{I}_{MN}$ and $\mathbf{W} = \boldsymbol{\Sigma}_w^{-1}$ correspond to the \ac{LS} and \ac{GLS} criteria, respectively. The matrix $\bar{\boldsymbol{\Xi}}(\boldsymbol{\theta})$ coincides with $\boldsymbol{\Xi}(\boldsymbol{\theta})$ \eqref{eq:Xi} if the \ac{HI} model \eqref{eq:r_vec} is adopted, or with the matrix whose $l$th column is $\mathbf{t}\odot\mathbf{b}(f_{\tau,l},f_{\nu,l})$ if the element-wise \ac{TF} model \eqref{eq:tf_model} of \cite{mirabella_spectrally_2026} is adopted; in fact, the vector form of the latter model is $\mathbf{r} = \mathbf{t}\odot\sum_{l=0}^{L-1}A_l\,\mathbf{b}(f_{\tau,l},f_{\nu,l}) + \mathbf{w}$ (see \eqref{eq:h_tf}), where $\mathbf{t} \triangleq \mathrm{vec}(\mathbf{T}(\mathbf{C}))$ and
\begin{equation}
    \mathbf{b}(f_\tau,f_\nu) \triangleq \mathbf{b}_N(-f_\nu)\otimes\mathbf{b}_M(f_\tau) \text{;}
    \label{eq:b_vec}
\end{equation}
here, $\mathbf{b}_X(f) \triangleq [1, \exp(-j2\pi f), \ldots, \exp(-j2\pi(X-1)f)]^T$ for any integer $X$. Consequently, the $(\tilde{k}+M\tilde{n})$th element of $\mathbf{b}(f_\tau,f_\nu)$ (the elements being numbered starting from zero) is $\exp(-j2\pi\tilde{k}f_\tau)\exp(j2\pi\tilde{n}f_\nu)$, i.e., $\mathbf{b}(f_\tau,f_\nu)$ collects the elements of the $M\times N$ matrix $[\exp(-j2\pi\tilde{k}f_\tau)\exp(j2\pi\tilde{n}f_\nu)]$ column by column, in the same order as $\mathbf{r}$ \eqref{eq:r_vec}.

If $\boldsymbol{\mu}_{\mathrm{t}}$ denotes the noiseless component\footnote{Note that this vector accounts for all the considered impairments.} of $\mathbf{r}$ \eqref{eq:r_vec}, the estimator \eqref{eq:mest}, as the \ac{SNR} increases, converges to the \emph{pseudo-true} parameter vector
\begin{equation}
    \boldsymbol{\eta}_0 = \arg\min_{\tilde{\boldsymbol{\eta}}}\bigl\|\mathbf{W}^{1/2}\bigl(\boldsymbol{\mu}_{\mathrm{t}}-\bar{\boldsymbol{\mu}}(\tilde{\boldsymbol{\eta}})\bigr)\bigr\|^2 \text{,}
    \label{eq:psi0}
\end{equation}
which differs, in general, from the true parameter vector $\boldsymbol{\eta}$. Moreover, its error covariance is lower bounded by the matrix (see \cite{fortunati_mcrb_2017})
\begin{equation}
    \mathrm{MCRB}(\boldsymbol{\eta}_0) = \mathbf{A}^{-1}\mathbf{B}\,\mathbf{A}^{-1} \text{,}
    \label{eq:MCRB}
\end{equation}
where the matrices $\mathbf{A}$ and $\mathbf{B}$, which depend on the Jacobian matrix $\bar{\mathbf{D}}$ of $\bar{\boldsymbol{\mu}}(\boldsymbol{\eta})$ evaluated at $\boldsymbol{\eta}_0$, on $\mathbf{W}$, on $\boldsymbol{\Sigma}_w$ and on the residual $\mathbf{e}_0 \triangleq \boldsymbol{\mu}_{\mathrm{t}}-\bar{\boldsymbol{\mu}}(\boldsymbol{\eta}_0)$, are defined in Appendix \ref{app:deriv} (see \eqref{eq:A_mcrb}--\eqref{eq:E_mcrb}, where the matrix $\mathbf{E}$, collecting the second-order derivatives of $\bar{\boldsymbol{\mu}}(\boldsymbol{\eta})$, is also defined). Consequently, the inequality
\begin{equation}
    \mathrm{MSE}(\hat{\theta}_p) \geq [\mathrm{MCRB}(\boldsymbol{\eta}_0)]_{p,p} + \bigl(\theta_{0,p}-\theta_p\bigr)^2 \text{,}
    \label{eq:mse_mcrb}
\end{equation}
holds, where $\mathrm{MSE}(\hat{\theta}_p)$ is the \ac{MSE} of the estimate $\hat{\theta}_p$ of the $p$th element of $\boldsymbol{\theta}$ and $\theta_{0,p}$ is the $p$th element of the pseudo-true vector $\boldsymbol{\theta}_0$. It is worth noting that:

1) If the assumed model is correct (e.g., the \ac{HI} model \eqref{eq:r_vec} is adopted in the absence of \acp{HWI}, so that $\mathbf{e}_0 = \mathbf{0}$, $\boldsymbol{\eta}_0 = \boldsymbol{\eta}$ and $\mathbf{E} = \mathbf{0}$; see \eqref{eq:E_mcrb} in Appendix \ref{app:deriv}) and $\mathbf{W} = \boldsymbol{\Sigma}_w^{-1}$, the \ac{MCRB} \eqref{eq:MCRB} coincides with the \ac{CRB} \eqref{eq:CRB}. If, instead, $\mathbf{W} = \mathbf{I}_{MN}$, a loss due to the correlation of the noise is found, since $\mathbf{A}^{-1}\mathbf{B}\mathbf{A}^{-1} \succeq (\sigma_w^2/2)[\Re\{\bar{\mathbf{D}}^H\boldsymbol{\Sigma}_w^{-1}\bar{\mathbf{D}}\}]^{-1}$, with equality if and only if $\boldsymbol{\Sigma}_w$ leaves the column space of $\bar{\mathbf{D}}$ invariant.

2) The second term appearing in the \ac{RHS} of \eqref{eq:mse_mcrb} is independent of the \ac{SNR} and represents the \emph{error floor} due to model mismatch; it can be evaluated by solving the noiseless problem \eqref{eq:psi0}, i.e., by feeding the estimator \eqref{eq:mest} with $\boldsymbol{\mu}_{\mathrm{t}}$.

3) The bound \eqref{eq:mse_mcrb} refers to a given realization of $\boldsymbol{\mu}_{\mathrm{t}}$; in the case of \ac{PA} nonlinearity and \ac{IQ} imbalance, it has to be averaged over the distributions of the pilot and of the target parameters.

\subsection{Cram\'er-Rao bound in the presence of phase noise}\label{sec:limits_pn}
Unlike the impairments considered in the previous subsections, \ac{PN} is a random disturbance; for this reason, its impact is assessed below through a generalization of the \ac{CRB} \eqref{eq:CRB}, which is obtained as a special case in the absence of \ac{PN}. In the following, its impact on delay and Doppler estimation is assessed under the assumption that its contribution is small, so that the approximation $\exp(j\psi_l(t)) \cong 1 + j\psi_l(t)$ can be adopted for the residual phase $\psi_l(t)$ affecting the $l$th path (see \eqref{eq:v_pn} below; the accuracy of this assumption is assessed in Subsec. \ref{sec:results_pn}). Then, the vector $\mathbf{r}$ \eqref{eq:r_vec} can be expressed as
\begin{equation}
    \mathbf{r} \cong \boldsymbol{\Xi}(\boldsymbol{\theta})\,\mathbf{a} + \mathbf{v} + \mathbf{w} \text{,}
    \label{eq:r_pn}
\end{equation}
where
\begin{equation}
    \mathbf{v} \triangleq j\sum_{l=0}^{L-1}\boldsymbol{\Phi}\,\mathrm{diag}(\mathbf{s}_l)\,\boldsymbol{\psi}_l
    \label{eq:v_pn}
\end{equation}
is the \ac{PN} contribution; here, $\boldsymbol{\Phi}$ is the $(MN)\times N_{\mathrm{t}}$ matrix representing the \ac{RX} filter bank (i.e., the discrete-time counterpart of \eqref{eq:fb}, mapping the $N_{\mathrm{t}}$ samples of its input, acquired at a rate much larger than the bandwidth of $s(t;\mathbf{C})$, into $\mathbf{r}$), $\mathbf{s}_l$ is the $N_{\mathrm{t}}$-dimensional vector collecting the samples of the noiseless echo associated with the $l$th path (i.e., of $\bar{A}_l\,s(t-\tau_l;\mathbf{C})\exp(j2\pi\nu_l t)$) and $\boldsymbol{\psi}_l$ is the vector of the samples of the residual phase affecting it, i.e., of $\psi_l(t) \triangleq \phi_{\mathrm{T}}(t-\tau_l)-\phi_{\mathrm{R}}(t)$ ($N_{\mathrm{t}}$ denotes the number of samples processed by the filter bank). Since $\{\psi_l(t)\}$ are real Gaussian processes, $\mathbf{v}$ is a zero-mean \emph{improper} Gaussian vector, i.e., a vector whose pseudo-covariance matrix $\mathbf{P}_v \triangleq \mathrm{E}\{\mathbf{v}\mathbf{v}^T\}$ does not vanish; this matrix and the covariance matrix $\mathbf{C}_v \triangleq \mathrm{E}\{\mathbf{v}\mathbf{v}^H\}$ are given by
\begin{equation}
    \mathbf{C}_v = \sum_{l,m=0}^{L-1}\mathbf{U}_l\mathbf{K}_{l,m}\mathbf{U}_m^H, \quad \mathbf{P}_v = -\sum_{l,m=0}^{L-1}\mathbf{U}_l\mathbf{K}_{l,m}\mathbf{U}_m^T \text{.}
    \label{eq:Cv_Pv}
\end{equation}
Here, $\mathbf{U}_l \triangleq \boldsymbol{\Phi}\,\mathrm{diag}(\mathbf{s}_l)$ and $\mathbf{K}_{l,m}$ is the cross-covariance matrix of $\boldsymbol{\psi}_l$ and $\boldsymbol{\psi}_m$, whose elements are evaluated in Appendix \ref{app:deriv} (see \eqref{eq:K_mono} and \eqref{eq:K_bist}).

Since the overall disturbance $\mathbf{n} \triangleq \mathbf{v}+\mathbf{w}$ is improper, the \ac{FIM} has to be evaluated on the basis of the augmented vector $\underline{\mathbf{r}} \triangleq [\mathbf{r}^T, \mathbf{r}^H]^T$; if the dependence of $\mathbf{C}_v$ and $\mathbf{P}_v$ on $\boldsymbol{\theta}$ is neglected, this leads to
\begin{equation}
    \mathbf{J}_{\mathrm{PN}} = \Re\bigl\{\underline{\mathbf{D}}^H\,\boldsymbol{\Gamma}^{-1}\,\underline{\mathbf{D}}\bigr\} \text{,}
    \label{eq:FIM_pn}
\end{equation}
where $\underline{\mathbf{D}} \triangleq [\mathbf{D}^T, \mathbf{D}^H]^T$, $\mathbf{D}$ has been defined after \eqref{eq:FIM} and
\begin{equation}
    \boldsymbol{\Gamma} \triangleq \begin{bmatrix} \sigma_w^2\boldsymbol{\Sigma}_w + \mathbf{C}_v & \mathbf{P}_v \\ \mathbf{P}_v^\ast & \bigl(\sigma_w^2\boldsymbol{\Sigma}_w + \mathbf{C}_v\bigr)^\ast \end{bmatrix}
    \label{eq:Gamma_aug}
\end{equation}
is the augmented covariance matrix of $\mathbf{n}$; note that, if $\mathbf{C}_v = \mathbf{P}_v = \mathbf{0}$ (i.e., in the absence of \ac{PN}), $\mathbf{J}_{\mathrm{PN}}$ \eqref{eq:FIM_pn} reduces to $\mathbf{J}$ \eqref{eq:FIM}. Moreover, the error covariance of an estimator ignoring \ac{PN} (e.g., the \ac{LS} estimator \eqref{eq:mest} with $\mathbf{W} = \mathbf{I}_{MN}$) is given by \eqref{eq:MCRB} with $\mathbf{E} = \mathbf{0}$ and
\begin{equation}
    \mathbf{B} = 2\,\Re\bigl\{\mathbf{D}^H(\sigma_w^2\boldsymbol{\Sigma}_w + \mathbf{C}_v)\mathbf{D} + \mathbf{D}^H\mathbf{P}_v\mathbf{D}^\ast\bigr\} \text{.}
    \label{eq:B_pn}
\end{equation}

It is important to note that:

1) In a \emph{monostatic} system, $\psi_l(t) = \phi(t-\tau_l)-\phi(t)$ (with $\phi(t) = \phi_{\mathrm{T}}(t) = \phi_{\mathrm{R}}(t)$) is the output of a linear time-invariant filter fed by $\phi(t)$, whose frequency response is $\exp(-j2\pi f\tau_l)-1$ and whose squared magnitude is $4\sin^2(\pi f\tau_l)$. Therefore, the \ac{PSD} of $\psi_l(t)$ is $4\sin^2(\pi f\tau_l)\,S_\phi(f)$; since $4\sin^2(\pi f\tau_l) \cong (2\pi f\tau_l)^2 \ll 1$ for $|f| \ll 1/\tau_l$, the matrices $\{\mathbf{K}_{l,m}\}$ \eqref{eq:K_mono} depend only on the spectral components of $\phi(t)$ at frequencies not much smaller than $1/\tau_l$ (i.e., on the high-frequency floor of the \ac{PSD} \eqref{eq:pn_psd}, generated by the employed \ac{VCO}). In a \emph{bistatic} system, instead, the term $c_{\mathrm{R}}(t,t^{\prime})$ appearing in \eqref{eq:K_bist} is common to all the paths, since the \ac{RX} \ac{PN} multiplies all the received echoes by $\exp(-j\phi_{\mathrm{R}}(t))$ (see \eqref{eq:z_rx}); its dominant low-frequency components generate a phase rotation and a frequency offset common to all the paths, which are canceled when the target parameters are referred to those of the direct path (see comment 2) on \eqref{eq:r_hwi}), whereas $c_{\mathrm{T}}(\cdot,\cdot)$ behaves as in the monostatic case, with $\tau_l$ replaced by the delay difference between the $l$th path and the direct path.

2) Since $\mathbf{P}_v \neq \mathbf{0}$, the amplitudes $\{A_l\}$ appearing in $\mathbf{D}$ must account for all the phase rotations affecting the useful signal (including those dropped in \eqref{eq:xi}); in fact, unlike the case of proper noise, the bound \eqref{eq:FIM_pn} depends on their phases.

\section{Hardware-Informed Estimation and Hardware Reuse}\label{sec:est}
In this section, an \ac{HI} estimator of the delays and Doppler shifts of the targets is developed directly on the basis of the \ac{HI} models derived in Secs.\ \ref{sec:model} and \ref{sec:limits}. More specifically, these models are cast in a unified form in Subsec. \ref{sec:est_model}, the estimator based on this form is derived in Subsec. \ref{sec:est_wave}, its initialization is discussed in Subsec. \ref{sec:est_init} and, finally, two hardware reuse strategies are illustrated in Subsec. \ref{sec:est_reuse}.

\subsection{Unified hardware-informed model}\label{sec:est_model}
All the \ac{HI} models considered in this manuscript can be expressed in the unified form
{
\begin{equation}
    \mathbf{r}_{\mathrm{HI}} = \boldsymbol{\Xi}_{\mathrm{HI}}(\boldsymbol{\theta})\,\mathbf{a}_{\mathrm{HI}} + \mathbf{n}_{\mathrm{HI}} \text{,}
    \label{eq:r_unified}
\end{equation}
where $\mathbf{r}_{\mathrm{HI}}$ is the observation vector, $\boldsymbol{\Xi}_{\mathrm{HI}}(\boldsymbol{\theta})$ is a matrix whose columns are known functions of the normalized delays and Doppler shifts collected in $\boldsymbol{\theta}$ (see \eqref{eq:Xi}), $\mathbf{a}_{\mathrm{HI}}$ is a vector of unknown amplitudes and $\mathbf{n}_{\mathrm{HI}}$ is a zero-mean Gaussian disturbance, whose covariance matrix is denoted $\boldsymbol{\Sigma}_{\mathrm{HI}}$. More specifically, the following four \emph{special cases} of \eqref{eq:r_unified}, each referring to a specific set of \acp{HWI}, are considered:

1) \emph{Ideal hardware}: $\mathbf{r}_{\mathrm{HI}} = \mathbf{r}$, $\boldsymbol{\Xi}_{\mathrm{HI}}(\boldsymbol{\theta}) = \boldsymbol{\Xi}(\boldsymbol{\theta})$, $\mathbf{a}_{\mathrm{HI}} = \mathbf{a}$ and $\boldsymbol{\Sigma}_{\mathrm{HI}} = \sigma_w^2\boldsymbol{\Sigma}_w$ (see \eqref{eq:r_vec}).

2) \emph{\ac{IQ} imbalance}: from \eqref{eq:r_hwi} it can be inferred that, in the presence of \ac{IQ} imbalance only, $\mathbf{r}_{\mathrm{HI}} = \mathbf{r}$, $\boldsymbol{\Sigma}_{\mathrm{HI}} = \sigma_w^2\boldsymbol{\Sigma}_w$, $\mathbf{a}_{\mathrm{HI}} = \mathbf{a}_{\mathrm{WL}} \triangleq [\mathbf{a}^T, (\mathbf{a}^{(\mathrm{T})})^T, (\mathbf{a}^{(\mathrm{R})})^T]^T$ and

\begin{equation}
    \boldsymbol{\Xi}_{\mathrm{HI}}(\boldsymbol{\theta}) = \boldsymbol{\Xi}_{\mathrm{WL}}(\boldsymbol{\theta}) \triangleq [\boldsymbol{\Xi}(\boldsymbol{\theta}),\ \breve{\boldsymbol{\Xi}}_{+}(\boldsymbol{\theta}),\ \breve{\boldsymbol{\Xi}}_{-}(\boldsymbol{\theta})] \text{;}
    \label{eq:r_wl}
\end{equation}
here, $\breve{\boldsymbol{\Xi}}_{+}(\boldsymbol{\theta})$ and $\breve{\boldsymbol{\Xi}}_{-}(\boldsymbol{\theta})$ are the $(MN)\times L$ matrices whose $l$th columns collect the $MN$ elements of $\{\xi_{\tilde{k},\tilde{n}}(\breve{\mathbf{X}};\tau_l-\tau_{\mathrm{r}},\nu_l)\}$ and $\{\xi_{\tilde{k},\tilde{n}}(\breve{\mathbf{X}};\tau_l-\tau_{\mathrm{r}},-\nu_l)\}$ \eqref{eq:xi}, respectively, ordered in the same way as $\mathbf{r}$ (see \eqref{eq:Xi} and \eqref{eq:r_hwi}; $\breve{\mathbf{X}}$ has been defined in comment 4) of Subsec. \ref{sec:model_exact}), whereas $\mathbf{a}^{(\mathrm{T})} \triangleq [A^{(\mathrm{T})}_0, \ldots, A^{(\mathrm{T})}_{L-1}]^T$ and $\mathbf{a}^{(\mathrm{R})} \triangleq [A^{(\mathrm{R})}_0, \ldots, A^{(\mathrm{R})}_{L-1}]^T$ collect the amplitudes of the images generated by the \ac{TX} and \ac{RX} \ac{IQ} imbalance, respectively (see \eqref{eq:r_hwi}). Note that: a) the dependence of $A^{(\mathrm{T})}_l$ and $A^{(\mathrm{R})}_l$ on $A_l$ is neglected, so that no knowledge of the imbalance parameters is required, at the price of $2L$ additional nuisance amplitudes; b) the image terms are not treated as interference, but contribute to the estimation of $\boldsymbol{\theta}$, since they depend on the same delays and Doppler shifts as the direct echoes; c) if only the \ac{RX} or the \ac{TX} \ac{IQ} imbalance is relevant, the contribution of $\breve{\boldsymbol{\Xi}}_{+}$ or $\breve{\boldsymbol{\Xi}}_{-}$, respectively, can be ignored in \eqref{eq:r_wl}.

3) \emph{Phase noise}: since the overall disturbance $\mathbf{n}$ appearing in \eqref{eq:r_pn} is improper, the augmented vector $\underline{\mathbf{r}}$ (see Subsec. \ref{sec:limits_pn}) is processed; then, $\mathbf{r}_{\mathrm{HI}} = \underline{\mathbf{r}}$, $\mathbf{a}_{\mathrm{HI}} = \mathbf{a}_{\mathrm{r}} \triangleq [\Re\{\mathbf{a}\}^T, \Im\{\mathbf{a}\}^T]^T$, $\boldsymbol{\Sigma}_{\mathrm{HI}} = \boldsymbol{\Gamma}$ \eqref{eq:Gamma_aug} and

\begin{equation}
    \boldsymbol{\Xi}_{\mathrm{HI}}(\boldsymbol{\theta}) = \underline{\boldsymbol{\Xi}}(\boldsymbol{\theta}) \triangleq \begin{bmatrix} \boldsymbol{\Xi}(\boldsymbol{\theta}) & j\boldsymbol{\Xi}(\boldsymbol{\theta}) \\ \boldsymbol{\Xi}^{\ast}(\boldsymbol{\theta}) & -j\boldsymbol{\Xi}^{\ast}(\boldsymbol{\theta}) \end{bmatrix} \text{;}
    \label{eq:H_wl}
\end{equation}
note that, in this case, $\mathbf{a}_{\mathrm{HI}}$ is a real vector.

4) \emph{\ac{PA} distortion}: if the \ac{PA} output is observed, the columns of $\boldsymbol{\Xi}(\boldsymbol{\theta})$ are replaced by the noiseless responses of the filter bank to this output (see Subsec. \ref{sec:est_reuse}); this case can be combined with case 2).

\subsection{Hardware-informed estimator}\label{sec:est_wave}
The proposed \ac{HI} estimator evaluates $\boldsymbol{\theta}$ and $\mathbf{a}_{\mathrm{HI}}$ by minimizing the cost function

\begin{equation}
    \Lambda_{\mathrm{HI}}(\boldsymbol{\theta},\mathbf{a}_{\mathrm{HI}}) \triangleq \bigl\|\mathbf{W}^{1/2}\bigl(\mathbf{r}_{\mathrm{HI}}-\boldsymbol{\Xi}_{\mathrm{HI}}(\boldsymbol{\theta})\,\mathbf{a}_{\mathrm{HI}}\bigr)\bigr\|^2 \text{,}
    \label{eq:cost_hi}
\end{equation}
which is obtained from that appearing in \eqref{eq:mest} by replacing $\mathbf{r}$ and $\bar{\boldsymbol{\mu}}(\tilde{\boldsymbol{\eta}})$ with $\mathbf{r}_{\mathrm{HI}}$ and $\boldsymbol{\Xi}_{\mathrm{HI}}(\boldsymbol{\theta})\mathbf{a}_{\mathrm{HI}}$ \eqref{eq:r_unified}, respectively; here, $\mathbf{W} = \boldsymbol{\Sigma}_{\mathrm{HI}}^{-1}$ (\ac{GLS} estimator) or $\mathbf{W} = \mathbf{I}$ (\ac{LS} estimator). Since \eqref{eq:r_unified} depends linearly on $\mathbf{a}_{\mathrm{HI}}$, for a given $\boldsymbol{\theta}$ the minimum is attained at
{
\begin{equation}
    \hat{\mathbf{a}}_{\mathrm{HI}}(\boldsymbol{\theta}) = \bigl(\boldsymbol{\Xi}_{\mathrm{HI}}^H(\boldsymbol{\theta})\,\mathbf{W}\,\boldsymbol{\Xi}_{\mathrm{HI}}(\boldsymbol{\theta})\bigr)^{-1}\boldsymbol{\Xi}_{\mathrm{HI}}^H(\boldsymbol{\theta})\,\mathbf{W}\,\mathbf{r}_{\mathrm{HI}} \text{;}
    \label{eq:a_hat}
\end{equation}
note that, in case 3), the \ac{RHS} of the last equation is real, because of the augmented structure of $\mathbf{r}_{\mathrm{HI}}$, $\boldsymbol{\Xi}_{\mathrm{HI}}(\boldsymbol{\theta})$ and $\mathbf{W}$. Substituting \eqref{eq:a_hat} in \eqref{eq:cost_hi} leads to the \emph{variable projection} problem \cite{golub_differentiation_1973}
{
\begin{equation}
    \hat{\boldsymbol{\theta}} = \arg\min_{\tilde{\boldsymbol{\theta}}}\bigl\|\mathbf{P}^{\perp}_{\mathbf{W}}(\tilde{\boldsymbol{\theta}})\,\mathbf{W}^{1/2}\mathbf{r}_{\mathrm{HI}}\bigr\|^2 \text{,}
    \label{eq:varpro}
\end{equation}
where $\mathbf{P}^{\perp}_{\mathbf{W}}(\boldsymbol{\theta})$ is the \emph{orthogonal projector} onto the orthogonal complement of the column space of $\mathbf{W}^{1/2}\boldsymbol{\Xi}_{\mathrm{HI}}(\boldsymbol{\theta})$. Problem \eqref{eq:varpro} is solved by the Gauss-Newton method, which, in its $i$th iteration, produces the new estimate
\begin{equation}
    \hat{\boldsymbol{\theta}}^{(i+1)} = \hat{\boldsymbol{\theta}}^{(i)} + \bigl[\Re\{\tilde{\mathbf{G}}^H\tilde{\mathbf{G}}\}\bigr]^{-1}\Re\bigl\{\tilde{\mathbf{G}}^H\mathbf{e}^{(i)}\bigr\} \text{,}
    \label{eq:gn}
\end{equation}
where $\tilde{\mathbf{G}} \triangleq \mathbf{P}^{\perp}_{\mathbf{W}}(\hat{\boldsymbol{\theta}}^{(i)})\,\mathbf{W}^{1/2}\mathbf{G}_{\mathrm{HI}}$, $\mathbf{e}^{(i)} \triangleq \mathbf{W}^{1/2}\bigl(\mathbf{r}_{\mathrm{HI}}-\boldsymbol{\Xi}_{\mathrm{HI}}(\hat{\boldsymbol{\theta}}^{(i)})\,\hat{\mathbf{a}}^{(i)}\bigr)$, $\hat{\mathbf{a}}^{(i)} \triangleq \hat{\mathbf{a}}_{\mathrm{HI}}(\hat{\boldsymbol{\theta}}^{(i)})$ \eqref{eq:a_hat} and $\mathbf{G}_{\mathrm{HI}}$ is the Jacobian matrix of $\boldsymbol{\Xi}_{\mathrm{HI}}(\boldsymbol{\theta})\,\mathbf{a}_{\mathrm{HI}}$ with respect to $\boldsymbol{\theta}$, evaluated at $\boldsymbol{\theta} = \hat{\boldsymbol{\theta}}^{(i)}$ and $\mathbf{a}_{\mathrm{HI}} = \hat{\mathbf{a}}^{(i)}$ (in case 1), $\mathbf{G}_{\mathrm{HI}}$ coincides with the matrix $\mathbf{G}$ defined after \eqref{eq:CRB}); the recursion is initialized with the coarse estimates defined in Subsec. \ref{sec:est_init}. Note that:

1) The derivatives of $\boldsymbol{\Xi}_{\mathrm{HI}}(\boldsymbol{\theta})$ are available in closed form (see \eqref{eq:dxi_dtau} and \eqref{eq:dxi_dnu} in Appendix \ref{app:deriv}); therefore, based on comment 3) of Subsec. \ref{sec:model_exact}, the computational cost of each iteration is linear in $MN$ in cases 1) and 2). This also holds for the \ac{GLS} estimator, for which $\mathbf{W}^{1/2} = \mathbf{L}_w^{-1}/\sigma_w$, where $\mathbf{L}_w$ is the lower triangular Cholesky factor\footnote{This matrix can be computed offline, since it depends on $p(t)$ and on $\bTD$ only.} of $\boldsymbol{\Sigma}_w$; in fact, since $\boldsymbol{\Sigma}_w$ is a band matrix (see Appendix \ref{app:deriv}), so is $\mathbf{L}_w$. In case 3), instead, $\boldsymbol{\Gamma}$ is not sparse, and the overall cost, which is proportional to $(MN)^3$, and its reduction are analyzed in Appendix \ref{app:deriv}; moreover, $\boldsymbol{\Gamma}$ depends on $\boldsymbol{\theta}$ and $\mathbf{a}$ through $\mathbf{C}_v$ and $\mathbf{P}_v$ \eqref{eq:Cv_Pv}, and is evaluated on the basis of the \ac{LS} estimates referring to case 1) and of the \ac{PSD} \eqref{eq:pn_psd}, which is assumed to be known. For this reason, the \ac{PN}-aware (i.e., \ac{GLS}) estimator of case 3) is justified only when \ac{PN} is the dominant impairment.

2) The \ac{GLS} estimator implements the \ac{ML} criterion for the special case of \eqref{eq:r_unified} it refers to (i.e., for the \acp{HWI} accounted for by $\boldsymbol{\Xi}_{\mathrm{HI}}(\boldsymbol{\theta})$ and $\boldsymbol{\Sigma}_{\mathrm{HI}}$); therefore, at high \ac{SNR}, it achieves the \ac{CRB} \eqref{eq:CRB} in case 1) and the bound \eqref{eq:FIM_pn} in case 3), whereas the accuracy of the \ac{LS} estimator is predicted by the \ac{MCRB} \eqref{eq:MCRB} (see comment 1) of Subsec. \ref{sec:limits_mcrb}).

3) The \ac{HA} element-wise \ac{TF} model \eqref{eq:tf_model} is exploited for initialization only; in other words, the proposed estimator is not a correction of an estimator based on that model, since its cost function relies on an \ac{HI} model in all the considered cases.

\subsection{Initialization}\label{sec:est_init}
The recursion \eqref{eq:gn} requires initial estimates falling in its convergence region. These are evaluated by means of a modified version of the \ac{NESCA} detailed in \cite[Alg. 1]{mirabella_spectrally_2026}, which relies on the element-wise \ac{TF} model \eqref{eq:tf_model}; this model is adopted in this step only, since: a) it allows a coarse search through the \ac{2D} \ac{FFT}, whereas the \ac{HI} model requires evaluating $\boldsymbol{\xi}(f_\tau,f_\nu)$ \eqref{eq:Xi} on a fine grid; b) its mismatch is small (see comment 2) of Subsec. \ref{sec:model_exact}). In the following, the $(\tilde{k},\tilde{n})$th element of the matrix $\mathbf{T}(\mathbf{C})$ is denoted $t[\tilde{k},\tilde{n}]$. \ac{NESCA} processes the matrix $\mathbf{R}\oslash\mathbf{T}(\mathbf{C})$: the initial estimates of the parameters of the strongest target are evaluated by locating the peak of its \ac{2D} periodogram and are refined by Newton iterations minimizing $\|\mathbf{R}\oslash\mathbf{T}(\mathbf{C})-\mathbf{H}\|_{\mathrm{F}}^2$ (see \eqref{eq:h_tf}); then, the contribution of the detected target is canceled and the procedure is repeated for the next dominant target. When a random pilot is employed, the $(\tilde{k},\tilde{n})$th element of $\mathbf{R}\oslash\mathbf{T}(\mathbf{C})$ is affected by a noise term of variance $\sigma_w^2/|t[\tilde{k},\tilde{n}]|^2$ and $|t[\tilde{k},\tilde{n}]|$ is approximately Rayleigh distributed (see Sec.\ \ref{sec:precoding}); consequently, both the periodogram and the cost function are dominated by the elements associated with small values of $|t[\tilde{k},\tilde{n}]|$. For this reason, the following modifications are introduced in the \ac{NESCA}:

1) The initial estimates of the delay and Doppler of each target are obtained by locating the corresponding peak in the \ac{2D} periodogram of $\mathbf{R}\odot\mathbf{T}^{\ast}(\mathbf{C})$ (i.e., of the output of a filter matched to the pilot), computed by means of an inverse \ac{FFT} along the subband dimension and of an \ac{FFT} along the \ac{TD} dimension (see \eqref{eq:h_tf}), with zero-padding factors $L_{\mathrm{r}}$ and $L_{\mathrm{c}}$, respectively.

2) The cost function minimized by the Newton iterations of the \ac{NESCA} is replaced by its weighted version
\begin{equation}
    \sum_{\tilde{k}=0}^{M-1}\sum_{\tilde{n}=0}^{N-1}|t[\tilde{k},\tilde{n}]|^2\,\Bigl|\frac{r[\tilde{k},\tilde{n}]}{t[\tilde{k},\tilde{n}]}-h[\tilde{k},\tilde{n}]\Bigr|^2 = \|\mathbf{R}-\mathbf{H}\odot\mathbf{T}(\mathbf{C})\|_{\mathrm{F}}^2 \text{,}
    \label{eq:wcost}
\end{equation}
where $h[\tilde{k},\tilde{n}]$ is expressed by \eqref{eq:h_tf}.

These modifications turn \ac{NESCA} into the \ac{ML} estimator for the element-wise \ac{TF} model in the presence of white noise (and leave it unchanged if $|t[\tilde{k},\tilde{n}]|$ is constant), without increasing its complexity, which is dominated by the zero-padded \ac{2D} \ac{FFT}, since the weights $\{|t[\tilde{k},\tilde{n}]|^2\}$ are computed once for each pilot.

\subsection{Hardware reuse}\label{sec:est_reuse}
The accuracy of the estimators illustrated above can be improved by exploiting the hardware already available in an \ac{ISAC} transceiver; two options are considered here.

\emph{Observation receiver in the presence of digital predistortion} (see Fig. \ref{fig:reuse}-(a)): a transmitter employing \ac{DPD} is equipped with an \emph{observation receiver}, which acquires the samples of $s_{\mathrm{PA}}(t)$ \eqref{eq:s_pa} for the adaptation of its \emph{predistorter} \cite{katz_evolution_2016}. When these samples are available to the sensing receiver, $\boldsymbol{\xi}(\mathbf{X};\tau,\nu)$ \eqref{eq:Xi} can be replaced by the noiseless response $\boldsymbol{\xi}_{\mathrm{PA}}(\tau,\nu)$ of the filter bank to $s_{\mathrm{PA}}(t-\tau)\exp(j2\pi\nu t)$, which accounts for the \ac{PA} distortion and for the \ac{TX} \ac{IQ} imbalance (see case 4) of Subsec. \ref{sec:est_model}); this response and its derivatives are computed in the frequency domain on the basis of the \ac{DFT} of the acquired samples, and the \ac{HI} estimator of Subsec. \ref{sec:est_wave} is then employed. It is important to point out that:

1) The distortion term $\delta_{\tilde{k},\tilde{n}}(\cdot,\cdot)$ appearing in \eqref{eq:r_hwi} becomes part of the useful signal, so that the error floor due to the \ac{PA} is removed if the observation receiver is ideal; otherwise, its noise and \acp{HWI} generate a model mismatch, whose impact can be assessed through the \ac{MCRB} \eqref{eq:mse_mcrb} and which is negligible as long as the \ac{SNR} of the observation receiver, directly coupled to the \ac{PA} output, exceeds the \ac{SDR} \eqref{eq:sdr_ibo} of the \ac{PA}.

2) Its complexity is analyzed in Appendix \ref{app:deriv} (see also Table \ref{tab:cplx}).

\emph{Direct path in bistatic links} (see Fig. \ref{fig:reuse}-(b)): in a \emph{bistatic} system, the \ac{CFO}, the \ac{TO} and the low-frequency components of the \ac{RX} \ac{PN} affect all the paths in the same way (see comment 2) on \eqref{eq:r_hwi} and comment 1) of Subsec. \ref{sec:limits_pn}). For this reason, the direct path, whose delay and Doppler shift are inferred from the geometry of the link, is estimated jointly with the targets and is taken as a reference; in other words, the delay and Doppler shift of the $l$th target are evaluated as $\hat{\tau}_l-\hat{\tau}_0$ and $\hat{\nu}_l-\hat{\nu}_0$, respectively ($l = 0$ refers to the direct path); note that, even in the absence of a direct path, the \ac{CFO} and the \ac{TO} can be estimated and removed by exploiting the echoes of static reflectors \cite{wang_clutter_2024}. Moreover, the residual \ac{PN} can be partly compensated for by modeling the $\tilde{n}$th column $\mathbf{r}_{\tilde{n}}$ of the $M\times N$ matrix $\mathbf{R}$ (see \eqref{eq:tf_model}; $\tilde{n} = 0, 1, \ldots, N-1$) as
\begin{equation}
    \mathbf{r}_{\tilde{n}} = \exp(j\vartheta_{\tilde{n}})\sum_{l=0}^{L-1}A_l\,\boldsymbol{\xi}_{\tilde{n}}(f_{\tau,l},f_{\nu,l}) + \mathbf{w}_{\tilde{n}} \text{,}
    \label{eq:cpe_model}
\end{equation}
where $\mathbf{w}_{\tilde{n}}$ is the $\tilde{n}$th column of $\mathbf{W}$, $\boldsymbol{\xi}_{\tilde{n}}(f_{\tau,l},f_{\nu,l})$ is the $M$-dimensional vector collecting the $\tilde{n}$th block of $M$ consecutive elements of $\boldsymbol{\xi}(f_{\tau,l},f_{\nu,l})$ \eqref{eq:Xi} (i.e., the elements $\{\xi_{\tilde{k},\tilde{n}}(\mathbf{X};\tau_l-\tau_{\mathrm{r}},\nu_l);\ \tilde{k} = 0, 1, \ldots, M-1\}$; see \eqref{eq:xi}) and $\vartheta_{\tilde{n}}$ is the \ac{CPE} affecting the $\tilde{n}$th sampling instant. The resulting estimator alternates the following two steps:

1) The \ac{HI} estimator of Subsec. \ref{sec:est_wave} is applied to the matrix obtained by multiplying the $\tilde{n}$th column of $\mathbf{R}$ by $\exp(-j\hat{\vartheta}_{\tilde{n}})$, where $\hat{\vartheta}_{\tilde{n}}$ is the current estimate of $\vartheta_{\tilde{n}}$ (with $\tilde{n} = 0, 1, \ldots, N-1$).

2) Each phase $\vartheta_{\tilde{n}}$ is estimated as the phase of the correlation between the $\tilde{n}$th column of $\mathbf{R}$ and that of the estimated noiseless observation, i.e., as $\hat{\vartheta}_{\tilde{n}} = \arg\{\hat{\boldsymbol{\mu}}_{\tilde{n}}^H\mathbf{r}_{\tilde{n}}\}$, where $\hat{\boldsymbol{\mu}}_{\tilde{n}} \triangleq \sum_{l}\hat{A}_l\,\boldsymbol{\xi}_{\tilde{n}}(\hat{f}_{\tau,l},\hat{f}_{\nu,l})$ and $\hat{A}_l$, $\hat{f}_{\tau,l}$ and $\hat{f}_{\nu,l}$ are the estimates provided by the previous step (see \eqref{eq:cpe_model}). The vector $[\hat{\vartheta}_0, \ldots, \hat{\vartheta}_{N-1}]^T$ is then projected onto the orthogonal complement of the space spanned by $[1, \ldots, 1]^T$ and $[0, 1, \ldots, N-1]^T$, since constant phase and linear phase trends cannot be distinguished from a phase term common to all the target amplitudes and from a common Doppler shift, respectively; note that only the \ac{PN} component common to all the paths is compensated for by the proposed approach.

\begin{figure}
\centering
\includegraphics[width=0.9\columnwidth]{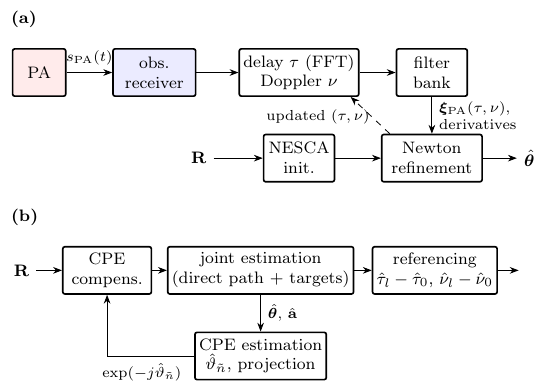}
\caption{Processing flows of the proposed hardware reuse strategies: (a) estimation based on the \ac{DPD} observation receiver; (b) direct-path referenced estimation with \ac{CPE} compensation in bistatic links.}
\label{fig:reuse}
\end{figure}

\section{Pilot Design and Precoding for Sensing}\label{sec:precoding}
The analysis illustrated in Subsecs.\ \ref{sec:limits_papr} and \ref{sec:limits_mcrb} shows that, in the presence of a nonlinear \ac{PA}, the achievable sensing accuracy depends on the \ac{PAPR} of the transmitted signal and, consequently, on the adopted pilot pattern. A random pilot or a data sequence, whose symbols are independently drawn from a zero-mean constellation (e.g., a \ac{PSK} or \ac{QAM} constellation), generates a matrix $\mathbf{T}(\mathbf{C})$ (see \eqref{eq:tf_model}) whose elements are approximately circularly-symmetric Gaussian, each of them being a linear combination of many independent symbols; consequently, $|t[\tilde{k},\tilde{n}]|$ is approximately Rayleigh distributed (i.e., it takes values close to zero with non-negligible probability), and $s(t;\mathbf{C})$ is approximately Gaussian, its \ac{PAPR} increasing as $\beta$ decreases (see Appendix \ref{app:papr})\footnote{These considerations refer to symbols linearly mapped onto the transmitted signal; nonlinear precoders exploiting constructively the inter-symbol and inter-carrier interference of non-orthogonal signals (e.g., see \cite{xu_design_2020}) might reduce the \ac{PAPR} of data-bearing \ac{SETFS} symbols too.}. A \ac{DD} \emph{impulse pilot} (similar to that adopted in \ac{OTFS} \cite{raviteja_embedded_2019}), whose only non-zero element is $c_{l,q}$, yields $\mathbf{X} = c_{l,q}\,\mathbf{f}_{M,l}\,\mathbf{f}_{N,q}^H$, where $\mathbf{f}_{X,l}$ is the $l$th column of $\mathbf{F}_{X,\beta}$, so that $|\mathbf{T}(\mathbf{C})|$ is almost uniform; however, for any $i$, the sum over $k$ appearing in the \ac{RHS} of \eqref{eq:s_t} is a Dirichlet kernel of order $M$, so that $s(t;\mathbf{C})$ is a periodic burst, whose \ac{PAPR} is of the order of $M$.

In the following, a pilot design aiming at a reference matrix $\mathbf{T}(\mathbf{C})$ with constant magnitude and, at the same time, at a transmitted signal with constant envelope is proposed. The pilot $\mathbf{C}$ has to be supported on the set $\mathcal{D}_{\mathrm{a}}$ of the active \ac{DD} bins only (see Subsec. \ref{sec:model_tx}) and is represented by the vector $\mathbf{c}$ collecting its $N_{\mathrm{u}}$ elements associated with $\mathcal{D}_{\mathrm{a}}$; then, $\mathrm{vec}(\mathbf{T}(\mathbf{C})) = \mathbf{A}_{\mathrm{T}}\mathbf{c}$ and $\mathbf{s} = \mathbf{A}_{\mathrm{S}}\mathbf{c}$, where $\mathbf{s}$ is the vector collecting $N_{\mathrm{s}}$ samples of $s(t;\mathbf{C})$ \eqref{eq:s_t} acquired over the symbol interval at a rate exceeding its bandwidth, and $\mathbf{A}_{\mathrm{T}} \triangleq \mathbf{G}_0\mathbf{E}_{\mathrm{c}}\boldsymbol{\Psi}\mathbf{S}$ and $\mathbf{A}_{\mathrm{S}} \triangleq \boldsymbol{\Omega}\mathbf{E}_{\mathrm{c}}\boldsymbol{\Psi}\mathbf{S}$ are $(MN)\times N_{\mathrm{u}}$ and $N_{\mathrm{s}}\times N_{\mathrm{u}}$ matrices, respectively, representing the (linear) \ac{TX}/\ac{RX} chain and the transmitter. Here, $\mathbf{S}$ is the $(MN)\times N_{\mathrm{u}}$ matrix specifying the active \ac{DD} bins (so that $\mathrm{vec}(\mathbf{C}) = \mathbf{S}\mathbf{c}$), $\boldsymbol{\Psi} \triangleq \mathbf{F}_{N,\bTD}^{\ast}\otimes\mathbf{F}_{M,\bFD}$ (so that $\mathrm{vec}(\mathbf{X}) = \boldsymbol{\Psi}\,\mathrm{vec}(\mathbf{C})$; see \eqref{eq:X}), $\mathbf{E}_{\mathrm{c}}$ is the matrix generating the cyclically extended version of $\mathrm{vec}(\mathbf{X})$, $\mathbf{G}_0$ is the matrix representing the \ac{2D} convolution with the kernel $g_{0,0}[m,q]$ \eqref{eq:g_kernel} (see \eqref{eq:xi_conv} and \eqref{eq:tf_model}), and $\boldsymbol{\Omega}$ is the matrix whose $n$th row collects the waveform samples $\{p(t_n-i\Tp)\exp(j2\pi f_k(t_n-i\Tp))\}$ appearing in \eqref{eq:s_t}, $t_n$ being the $n$th sampling instant. Based on these results, our pilot design method consists in solving the problem
\begin{multline}
    \min_{\mathbf{c},\,\boldsymbol{\vartheta}_{\mathrm{T}},\,\boldsymbol{\vartheta}_{\mathrm{S}}} \ \ w_{\mathrm{T}}\bigl\|\gamma_{\mathrm{T}}\mathbf{A}_{\mathrm{T}}\mathbf{c} - \exp(j\boldsymbol{\vartheta}_{\mathrm{T}})\bigr\|^2 \\
    + w_{\mathrm{S}}\bigl\|\gamma_{\mathrm{S}}\mathbf{A}_{\mathrm{S}}\mathbf{c} - \exp(j\boldsymbol{\vartheta}_{\mathrm{S}})\bigr\|^2 + \lambda\|\mathbf{c}\|^2 \text{,}
    \label{eq:pilot_design}
\end{multline}
where $\exp(j\boldsymbol{\vartheta})$ denotes the vector whose elements are $\{\exp(j\vartheta_i)\}$, $\gamma_{\mathrm{T}}$ and $\gamma_{\mathrm{S}}$ are normalization factors\footnote{These factors are given by $\gamma_{\mathrm{T}} = (MN\,N_{\mathrm{u}})^{1/2}/\|\mathbf{A}_{\mathrm{T}}\|_{\mathrm{F}}$ and $\gamma_{\mathrm{S}} = (N_{\mathrm{s}}N_{\mathrm{u}})^{1/2}/\|\mathbf{A}_{\mathrm{S}}\|_{\mathrm{F}}$, so that, if $\mathbf{c}$ is a random vector with unit norm and independent elements, the mean energies of $\gamma_{\mathrm{T}}\mathbf{A}_{\mathrm{T}}\mathbf{c}$ and $\gamma_{\mathrm{S}}\mathbf{A}_{\mathrm{S}}\mathbf{c}$ are equal to those of $\exp(j\boldsymbol{\vartheta}_{\mathrm{T}})$ and $\exp(j\boldsymbol{\vartheta}_{\mathrm{S}})$, i.e., to $MN$ and $N_{\mathrm{s}}$, respectively.}, $w_{\mathrm{T}}$ and $w_{\mathrm{S}}$ are weights trading off the uniformity of $|\mathbf{T}(\mathbf{C})|$ against the \ac{PAPR}, and $\lambda$ is a regularization parameter. Problem \eqref{eq:pilot_design} is solved by alternating the closed-form updates of the phase vectors (i.e., $\boldsymbol{\vartheta}_{\mathrm{T}} = \arg(\mathbf{A}_{\mathrm{T}}\mathbf{c})$ and $\boldsymbol{\vartheta}_{\mathrm{S}} = \arg(\mathbf{A}_{\mathrm{S}}\mathbf{c})$) with the regularized \ac{LS} update of $\mathbf{c}$; finally, the obtained pilot vector is scaled in a way that the energy $\|\mathbf{A}_{\mathrm{S}}\mathbf{c}\|^2$ of the transmitted samples equals the reference energy
\begin{equation}
    \mathcal{E}_{\mathrm{ref}} \triangleq \mathrm{E}\bigl\{\|\mathbf{A}_{\mathrm{S}}\mathbf{c}_{\mathrm{r}}\|^2\bigr\} = \|\mathbf{A}_{\mathrm{S}}\|_{\mathrm{F}}^2 \text{,}
    \label{eq:E_ref}
\end{equation}
i.e., the average energy of a random pilot vector $\mathbf{c}_{\mathrm{r}}$, whose elements are independent zero-mean random variables with unit average energy (note that $\mathcal{E}_{\mathrm{ref}}$ does not depend on the adopted constellation, since $\mathrm{E}\{\mathbf{c}_{\mathrm{r}}\mathbf{c}_{\mathrm{r}}^H\} = \mathbf{I}_{N_{\mathrm{u}}}$). The resulting procedure is summarized in Algorithm \ref{alg:pilot}.

\begin{algorithm}
    \small
	\textbf{Input:} The matrices $\mathbf{A}_{\mathrm{T}}$ and $\mathbf{A}_{\mathrm{S}}$ and the normalization factors $\gamma_{\mathrm{T}}$ and $\gamma_{\mathrm{S}}$ appearing in \eqref{eq:pilot_design}, the weights $w_{\mathrm{T}}$ and $w_{\mathrm{S}}$, the regularization parameter $\lambda$, the overall number of iterations $N_{\mathrm{it}}$ and of restarts $N_{\mathrm{rs}}$, and an initial $N_{\mathrm{u}}$-dimensional vector $\mathbf{c}_0$.

	\nl\textbf{Initialization:} Compute $\tilde{\mathbf{A}} \triangleq [\sqrt{w_{\mathrm{T}}}\gamma_{\mathrm{T}}\mathbf{A}_{\mathrm{T}}^T, \sqrt{w_{\mathrm{S}}}\gamma_{\mathrm{S}}\mathbf{A}_{\mathrm{S}}^T]^T$ and $\mathbf{B}_{\mathrm{p}} \triangleq (\tilde{\mathbf{A}}^H\tilde{\mathbf{A}}+\lambda\mathbf{I}_{N_{\mathrm{u}}})^{-1}\tilde{\mathbf{A}}^H$, so that $\mathbf{B}_{\mathrm{p}}\mathbf{u}$ minimizes \eqref{eq:pilot_design} for given phase vectors.

	\nl\textbf{Alternating projections:}
	\For {$r=1$ to $N_{\mathrm{rs}}$}{
	    Set $\mathbf{c} = \mathbf{c}_0$ (if $r = 1$) or initialize $\mathbf{c}$ with random phases (if $r > 1$).

	    \For {$n=1$ to $N_{\mathrm{it}}$}{
	        Update the phase vectors as $\boldsymbol{\vartheta}_{\mathrm{T}} = \arg(\mathbf{A}_{\mathrm{T}}\mathbf{c})$ and $\boldsymbol{\vartheta}_{\mathrm{S}} = \arg(\mathbf{A}_{\mathrm{S}}\mathbf{c})$ (see \eqref{eq:pilot_design}), compute $\mathbf{u} = [\sqrt{w_{\mathrm{T}}}\exp(j\boldsymbol{\vartheta}_{\mathrm{T}})^T, \sqrt{w_{\mathrm{S}}}\exp(j\boldsymbol{\vartheta}_{\mathrm{S}})^T]^T$ and set $\mathbf{c} = \mathbf{B}_{\mathrm{p}}\mathbf{u}$.
	    }
	    Store $\mathbf{c}$ if it minimizes the weighted envelope ripple $w_{\mathrm{T}}\,\varsigma(\mathbf{A}_{\mathrm{T}}\mathbf{c}) + w_{\mathrm{S}}\,\varsigma(\mathbf{A}_{\mathrm{S}}\mathbf{c})$, where $\varsigma(\mathbf{y})$ denotes the ratio between the standard deviation and the mean of the magnitudes of the elements of $\mathbf{y}$.
	}

	\nl\textbf{Scaling:} Scale the stored vector $\mathbf{c}$ in a way that the energy of $\mathbf{A}_{\mathrm{S}}\mathbf{c}$ equals the reference energy $\mathcal{E}_{\mathrm{ref}}$ \eqref{eq:E_ref}.

	\textbf{Output:} The pilot matrix $\mathbf{C}$, obtained by mapping $\mathbf{c}$ onto the active \ac{DD} bins.

	\caption{Pilot design for sensing}
	\label{alg:pilot}
\end{algorithm}

\begin{figure*}
\centering
\includegraphics[width=0.8\textwidth]{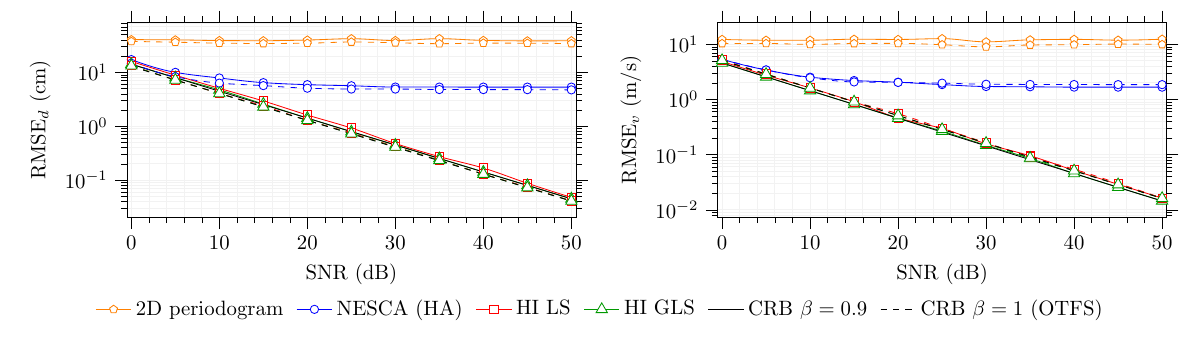}
\vspace{-2ex}
\caption{Average range $\mathrm{RMSE}_{d}$ (left) and velocity $\mathrm{RMSE}_{v}$ (right) versus \ac{SNR} for $L = 3$ targets in the absence of \acp{HWI}; \ac{HA} periodogram-based estimator and \ac{NESCA}, \ac{HI} \ac{LS} and \ac{GLS} estimators and \ac{CRB} are considered for $\beta = 0.9$ (solid lines) and $\beta = 1$ (dashed lines).}
\label{fig:rmse_ideal}
\end{figure*}
It is worth noting that:

1) The \emph{regularization term} appearing in the \ac{RHS} of \eqref{eq:pilot_design} is essential if $\beta<1$; in fact, since $\boldsymbol{\Psi}$ has many small singular values (see Appendix \ref{app:papr}), the unregularized solution exploits its near-null space, so that its energy in the \ac{DD} domain becomes much larger than that of the transmitted signal.

2) Since the envelope of the designed pilot is approximately constant, its \ac{PAPR} does not depend on the compression factors; therefore, the \ac{PAPR} penalty of \ac{SETFS} is not intrinsic to the waveform, but originates from the randomness of the transmitted symbols; in a multiple-antenna transceiver, this result holds for each antenna if the pilot is transmitted through an analog beamformer, which does not modify the signal envelope, whereas digital precoding generally modifies the envelope of each antenna signal.

3) The pilot depends on $p(t)$, on the compression factors and on the set of active \ac{DD} bins only; therefore, it is designed offline and stored (e.g., as a sequence of \ac{TF} samples), i.e., no online computation is required. Its offline cost is evaluated in Appendix \ref{app:deriv}.

%
\section{Numerical Results}\label{sec:results}
In this section, the accuracy of the estimators illustrated in Sec.\ \ref{sec:est} is assessed by means of computer simulations and is compared with the bounds derived in Sec.\ \ref{sec:limits}; moreover, the benefits of the pilot design of Sec.\ \ref{sec:precoding} are assessed. After describing the simulation setup, the results referring to ideal hardware, \ac{PA} nonlinearity, \ac{IQ} imbalance, \ac{PN} and simultaneous impairments are illustrated in Subsecs.\ \ref{sec:results_ideal}, \ref{sec:results_pa}, \ref{sec:results_iq}, \ref{sec:results_pn} and \ref{sec:results_ext}, respectively. In our simulations, unless otherwise stated, the parameters listed in Table \ref{tab:par} have been adopted and multiple targets have been considered (namely, $L=3$ and a direct path is also present in the bistatic scenario analyzed in Subsec. \ref{sec:results_pn}). The parameters of the $l$th target are selected as
\begin{equation}
    \tau _{l} = \tau _{0} + l{\,}\tau _{\mathrm {res}} {\,}\bar{\tau} {\,}, \quad \nu _{l} = \nu _{0} + l{\,}\nu _{\mathrm {res}} {\,}\bar{\nu} \text{,}
    \label{eq:delay_Dopplers_sim}
\end{equation}
with $l=0,1,\ldots, L-1$; here, $\tau _{0}$ and $\nu _{0}$, denoting the delay and Doppler associated with the first path (i.e., for $l=0$), are assumed to be uniformly distributed over the intervals $[0.09\Tp, 0.11\Tp]$ and $[4.4, 5.4]$ kHz, respectively. The magnitude of the amplitude $A_l$ is uniformly distributed over the interval $[0.8, 1]$, whereas its phase is uniformly distributed over $[0, 2\pi)$. Moreover, in \eqref{eq:delay_Dopplers_sim}, $\tau_{\mathrm{res}} \triangleq 1/(MF) = \Tp/M \cong 72$ ns and $\nu_{\mathrm{res}} \triangleq 1/(N\Tp) \cong 13.5$ kHz (for $\beta = 0.9$) denote the delay and Doppler resolutions, respectively, whereas $\bar{\tau}$ and $\bar{\nu}$ define the normalized spacing factors for delay and Doppler dimensions, respectively (in our simulations they are both set to $1.5$). The choice $L=3$ represents a simple multi-target scenario, whereas the selected spacing factors ensure that the targets are resolvable, but close enough to make the mutual leakage of their echoes relevant.

The resulting delays and the Doppler shifts are off-grid and are positioned away from the nearest grid points, providing a challenging scenario for the element-wise \ac{TF} model (see comment 2) of Subsec. \ref{sec:model_exact}); note also that, at $f_{\mathrm{c}} = 5.8$ GHz, a monostatic Doppler shift of $5.4$ kHz corresponds to a radial velocity of approximately $140$ m/s.

Unless differently stated, the pilot matrix $\mathbf{C}$ consists of \ac{QPSK} symbols, independently generated in each trial, and the transmitted energy is the same for all the considered pilots; in Algorithm \ref{alg:pilot}, $\mathbf{c}_0$ is the \ac{LS} projection onto the active \ac{DD} bins of a \ac{2D} Zadoff-Chu sequence defined in the \ac{TF} domain. Estimation accuracy is assessed in terms of the \acp{RMSE} averaged over the targets, i.e., of $\mathrm{RMSE}_{x} \triangleq (\frac{1}{L}\sum_{l}\mathrm{E}\{(\hat{x}_l-x_l)^2\})^{1/2}$, where $x_l$ is the delay $\tau_l$, the Doppler shift $\nu_l$, the range $d_l$ or the radial velocity $v_l$ of the $l$th target. These quantities are evaluated versus the \ac{SNR}, defined as $\mathrm{SNR} \triangleq \sum_l|A_l|^2/(L\sigma_w^2)$ (see \eqref{eq:r_exact} and \eqref{eq:Sigma_w}), or, in the presence of \acp{HWI}, versus the parameter quantifying the impairment level for $\mathrm{SNR} = 50$ dB, so that the \emph{error floor} due to the impairment is unveiled. Each point of the following figures and of Table \ref{tab:comb} is obtained by averaging over the number of Monte Carlo trials listed in Table \ref{tab:par}; in each trial, the pilot (if random), the target parameters and the noise are independently generated. Finally, unless otherwise stated, the results referring to $\beta = 0.9$ and $\beta = 0.8$ are compared with those referring to $\beta = 1$, i.e., to \ac{OTFS}-\ac{DCP}. Note that all the considered waveforms convey the same number of \ac{DD} symbols, so that their bandwidth $MF$ and duration $N\Tp$ are proportional to $\beta$ and $1/\beta$, respectively; this allows us to assess the impact of the non-orthogonality of \ac{SETFS} on the \acp{HWI}, the effect of the different bandwidth and duration being accounted for by the \ac{CRB}.

\begin{table}
\caption{Parameters adopted in our simulations.}
\label{tab:par}
\centering
\renewcommand{\arraystretch}{1.1}
\footnotesize
\begin{tabular}{ll}
\hline
Parameter & Value \\
\hline
Grid size & $M = N = 32$ \\
Symbol interval & $T_{\mathrm{s}} = 1/(N\Delta f)$, $\Delta f = 15$ kHz \\
Compression factors & $\bTD = \bFD = \beta \in \{1, 0.9, 0.8\}$ \\
Pulse $p(t)$ & \ac{RRC}, $\alpha = 0.15$, $L_{\mathrm{p}} = 10$, $L_{\mathrm{t}} = 4$ \\
Cyclic prefixes & $N_{\mathrm{cp}} = N/16$, $M_{\mathrm{cp}} = M_{\mathrm{po}} = 1$ \\
Suppressed carriers & $N_{\mathrm{z}} = 5$ \\
Carrier frequency & $f_{\mathrm{c}} = 5.8$ GHz \\
Sampling rate of $s(t)$ & $Q/T_{\mathrm{s}}$, $Q = 128$ \\
\ac{PA} & Model \cite{rapp_effects_1991}, smoothness factor $p_{\mathrm{R}} = 2$ \\
\ac{PN} & Base-station model of \cite{3gpp_tr38803}, $B_{\mathrm{L}} = 112$ kHz \\
Oversampling factors &  $L_{\mathrm{r}} = L_{\mathrm{c}} = 8$ \\
Designed pilot & $w_{\mathrm{T}}\!=\!w_{\mathrm{S}}\!=\!1$, $\lambda\!=\!10$, $N_{\mathrm{it}}\!=\!200$, $N_{\mathrm{rs}}\!=\!5$ \\
CFAR detector & $P_{\mathrm{FA}} = 10^{-4}$, $1$ guard / $3$ training cells \\
$\#$ Monte Carlo trials & $N_{\rm mc}=1000$ \\
\hline
\end{tabular}
\end{table}

\subsection{Performance analysis under ideal hardware} \label{sec:results_ideal}
In Fig. \ref{fig:rmse_ideal}, the \ac{RMSE} performance achieved by the estimator based on the \ac{2D} periodogram of $\mathbf{R}\odot\mathbf{T}^{\ast}(\mathbf{C})$ (i.e., on the first step of the \ac{NESCA}, with the same oversampling factors), by the original \ac{NESCA} (which is \ac{HA}, since it relies on the element-wise \ac{TF} model) and by the \ac{HI} \ac{LS} and \ac{GLS} estimators of Subsec. \ref{sec:est_wave} in the absence of \acp{HWI} is shown versus the \ac{SNR}; the \ac{CRB} \eqref{eq:CRB} is also shown for comparison. In the periodogram-based estimator, the $L$ targets are associated with the $L$ strongest local maxima of the periodogram declared by a \ac{CFAR} detector. These results lead to the following conclusions:

1) The \ac{RMSE} of the \ac{HA} \ac{NESCA} exhibits an error floor for $\mathrm{SNR} \geq 20$ dB (approximately equal to $5.3$ cm and $1.7$ m/s for $\beta = 0.9$, and to $4.7$ cm and $1.9$ m/s for $\beta = 1$); this is due to the mismatch between the element-wise \ac{TF} model and the actual received signal, i.e., to the dependence of the kernel \eqref{eq:g_kernel} on the target delay and Doppler shift (see comment 2) of Subsec. \ref{sec:model_exact}). The periodogram-based estimator exhibits a larger floor (approximately $0.39$ m and $12$ m/s for $\beta = 0.9$), which coincides with the values corresponding to the standard deviations $\Tp/(\sqrt{12}L_{\mathrm{r}}M)$ and $1/(\sqrt{12}L_{\mathrm{c}}N\Tp)$ of an error uniformly distributed over a step of its frequency grid; hence, this estimator is not considered in the following.

2) Neither \ac{HI} estimator exhibits an error floor; for instance, for $\mathrm{SNR} = 50$ dB and $\beta = 0.9$, the \ac{GLS} estimator achieves $\mathrm{RMSE}_{d} \cong 0.45$ mm and $\mathrm{RMSE}_{v} \cong 1.5$ cm/s, i.e., an accuracy two orders of magnitude better than that of the \ac{HA} \ac{NESCA}. When $\beta = 1$, the \ac{LS} and \ac{GLS} estimators perform similarly and approach the \ac{CRB} over the whole \ac{SNR} range. When $\beta = 0.9$, instead, the \ac{GLS} estimator achieves the \ac{CRB}, whereas the \ac{RMSE} of the \ac{LS} estimator is approximately $7\%$ (delay) and $13\%$ (Doppler) larger at high \ac{SNR}, because of the noise correlation discussed in Subsec. \ref{sec:limits_crb}; the \ac{CRB} evaluated neglecting this correlation, instead, is optimistic by approximately $1\%$, $7\%$ and $10\%$ for $\beta = 1$, $0.9$ and $0.8$, respectively.

The order of the number of complex multiplications required by the considered estimators is summarized in Table \ref{tab:cplx} (see Appendix \ref{app:deriv}), where the \ac{2D} periodogram is a common initialization step. Since a few iterations are sufficient for the convergence of the \ac{HI} estimators, the cost of the \ac{LS}, \ac{GLS} and \ac{WL} estimators is comparable with that of the \ac{NESCA}, whereas the \ac{DPD}-based estimator is more demanding, since it processes the oversampled \ac{PA} output ($Q = 128$), and the cost of the \ac{PN}-aware one grows as $(MN)^3$.

\subsection{Performance analysis under power amplifier nonlinearity}\label{sec:results_pa}
\begin{figure*}
\centering
\includegraphics[width=0.8\textwidth]{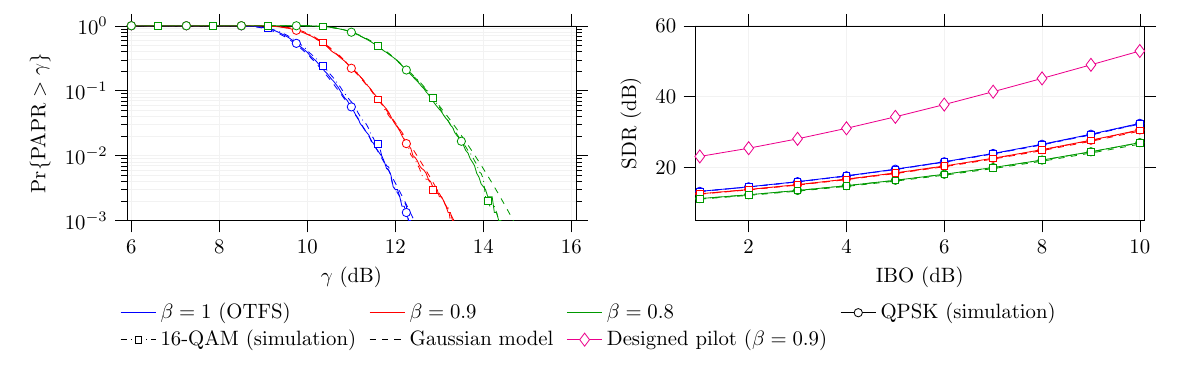}
\caption{Complementary cumulative distribution function of the \ac{PAPR} (left) and signal-to-distortion ratio versus \ac{IBO} (right) of \ac{SETFS} for random \ac{QPSK} and 16-\ac{QAM} pilots and $\beta \in \{1, 0.9, 0.8\}$, and for the designed pilot (right, $\beta = 0.9$): simulation results and Gaussian model of Appendix \ref{app:papr}.}
\label{fig:papr}
\end{figure*}
\begin{figure*}
\centering
\includegraphics[width=0.8\textwidth]{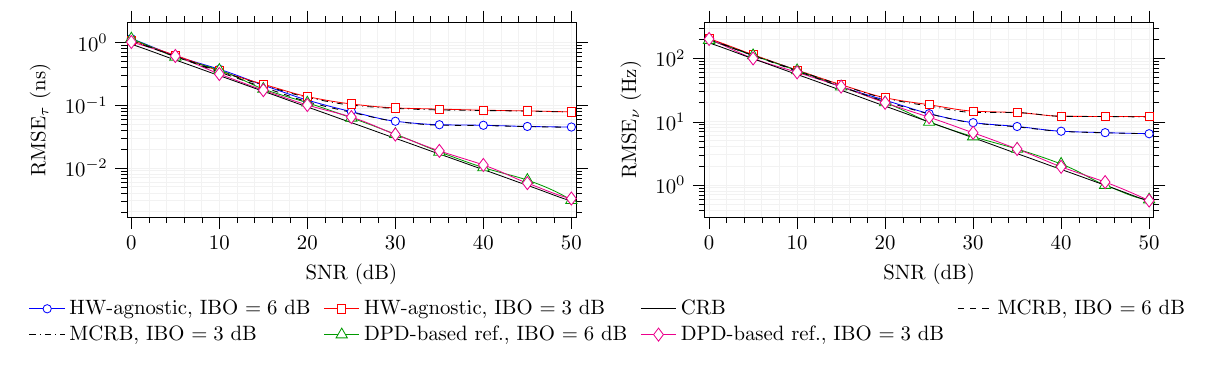}
\vspace{-2ex}
\caption{Average $\mathrm{RMSE}_{\tau}$ (left) and $\mathrm{RMSE}_{\nu}$ (right) versus \ac{SNR} in the presence of \ac{PA} nonlinearity ($\beta = 0.9$, $\mathrm{IBO} \in \{3, 6\}$ dB); \ac{HA} estimator, its \ac{MCRB}, \ac{DPD}-based estimator and \ac{CRB} are considered.}
\label{fig:rmse_pa}
\end{figure*}
\begin{figure*}
\centering
\includegraphics[width=0.8\textwidth]{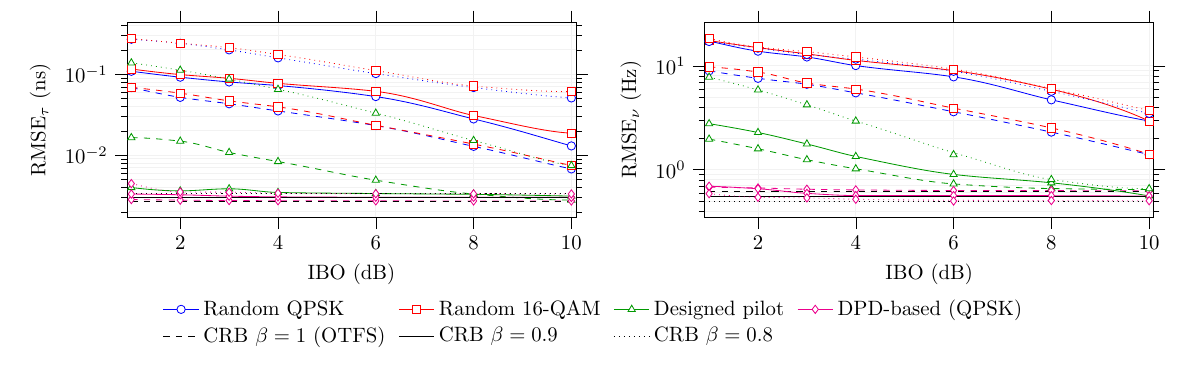}
\vspace{-2ex}
\caption{Average $\mathrm{RMSE}_{\tau}$ (left) and $\mathrm{RMSE}_{\nu}$ (right) versus \ac{IBO} for $\mathrm{SNR} = 50$ dB and $\beta \in \{1, 0.9, 0.8\}$; the \ac{HA} estimator is considered for random \ac{QPSK}, random 16-\ac{QAM} and designed pilots, and the \ac{DPD}-based estimator and the \ac{CRB} are also shown.}
\label{fig:floor_pa}
\end{figure*}
\begin{figure*}
\centering
\includegraphics[width=0.8\textwidth]{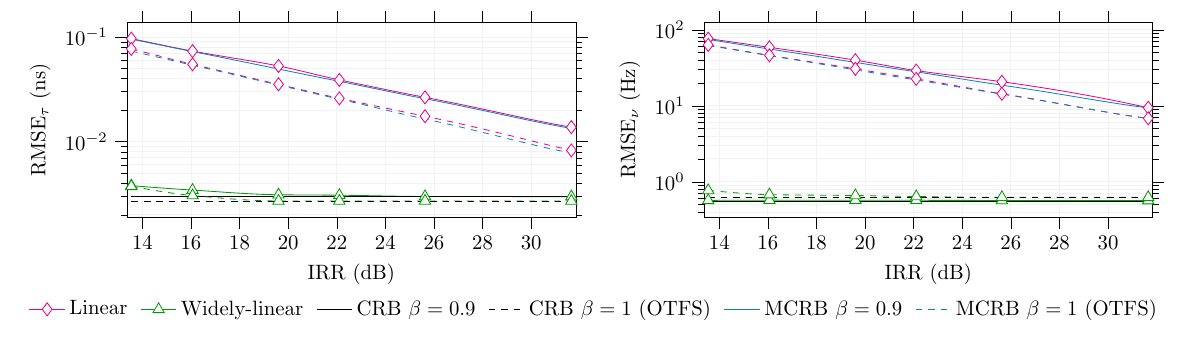}
\vspace{-2ex}
\caption{Average $\mathrm{RMSE}_{\tau}$ (left) and $\mathrm{RMSE}_{\nu}$ (right) versus \ac{IRR} for $\mathrm{SNR} = 50$ dB, $\beta = 0.9$ (solid lines) and $\beta = 1$ (dashed lines); linear estimator, its \ac{MCRB}, \ac{WL} estimator and \ac{CRB} are considered.}
\label{fig:floor_iq}
\end{figure*}
The \ac{CCDF} of the \ac{PAPR} and the \ac{SDR} \eqref{eq:sdr_ibo} of a \ac{SETFS} symbol conveying random \ac{QPSK} and 16-\ac{QAM} pilots have been evaluated for $\beta \in \{1, 0.9, 0.8\}$ and compared with the predictions of the Gaussian model of Appendix \ref{app:papr} (see Fig. \ref{fig:papr}); the \ac{SDR} of the pilot designed in Sec.\ \ref{sec:precoding} has also been evaluated. These results deserve the following comments:

1) The \ac{PAPR} level exceeded with probability $10^{-2}$ is approximately equal to $11.7$, $12.4$ and $13.7$ dB for $\beta = 1$, $0.9$ and $0.8$, respectively; the corresponding \ac{SDR} loss with respect to \ac{OTFS} is approximately $0.8$ and $2.5$ dB at $\mathrm{IBO} = 3$ dB. The 16-\ac{QAM} results closely match those obtained with \ac{QPSK}, since the \ac{TV} power of the Gaussian model depends on the second-order statistics of the transmitted symbols only; the model error does not exceed $0.15$ dB (\ac{PAPR}) and $0.4$ dB (\ac{SDR}).

2) The designed pilot achieves a \ac{PAPR} of $4.9$, $3.9$ and $4.5$ dB for $\beta = 1$, $0.9$ and $0.8$, respectively, and an \ac{SDR} gain of approximately $13$ dB for $\beta = 0.9$; on the contrary, the \ac{PAPR} of the embedded \ac{DD} pilot of \cite{raviteja_embedded_2019} is approximately $6$ dB larger than that of random pilots.

In Fig. \ref{fig:rmse_pa}, the \ac{RMSE} of the \ac{LS} estimator of Subsec. \ref{sec:est_wave} (which is \ac{HA}, since it ignores the \ac{PA} distortion) and that of the \ac{DPD}-based estimator of Subsec. \ref{sec:est_reuse} are shown versus the \ac{SNR} for $\beta = 0.9$ and $\mathrm{IBO} \in \{3, 6\}$ dB, together with the \ac{MCRB} \eqref{eq:mse_mcrb} of the former and the \ac{CRB}. The \ac{HA} estimator exhibits an error floor for $\mathrm{SNR} \geq 30$ dB, approximately equal to $0.045$ ns and $6.5$ Hz ($0.08$ ns and $12$ Hz) for $\mathrm{IBO} = 6$ ($3$) dB; its \ac{RMSE} is accurately predicted by the \ac{MCRB} over the whole \ac{SNR} range. In contrast, the \ac{DPD}-based estimator achieves the \ac{CRB} because the \ac{PA} distortion is incorporated into the useful signal.

The dependence of the error floor on the \ac{IBO} is analyzed in Fig. \ref{fig:floor_pa} for random \ac{QPSK} and 16-\ac{QAM} pilots and for the designed pilot. These results show that:

1) The error floor decreases as the \ac{IBO} increases and, for a given \ac{IBO}, increases as $\beta$ decreases (e.g., at $\mathrm{IBO} = 6$ dB, $\mathrm{RMSE}_{\tau} \cong 0.023$, $0.053$ and $0.10$ ns for $\beta = 1$, $0.9$ and $0.8$, respectively), consistently with the \ac{SDR} loss.

2) The floors of 16-\ac{QAM} pilots are slightly larger than those of \ac{QPSK} pilots for $\beta < 1$ and large \ac{IBO} (e.g., $0.062$ versus $0.053$ ns for $\beta = 0.9$ and $\mathrm{IBO} = 6$ dB), because the non-constant amplitude of 16-\ac{QAM} symbols increases the higher-order moments of $s(t;\mathbf{C})$.

3) The designed pilot reduces the error floor by a factor ranging from approximately $2$ ($\beta = 0.8$, $\mathrm{IBO} = 1$ dB) to more than $10$ ($\beta = 0.9$); for instance, for $\beta = 0.9$ and $\mathrm{IBO} = 1$ dB, $\mathrm{RMSE}_{\nu}$ decreases from $17$ to $2.8$ Hz and $\mathrm{RMSE}_{\tau}$ approaches the \ac{CRB}. In all cases, the \ac{DPD}-based estimator is close to the \ac{CRB}.

\begin{figure*}
\centering
\includegraphics[width=0.8\textwidth]{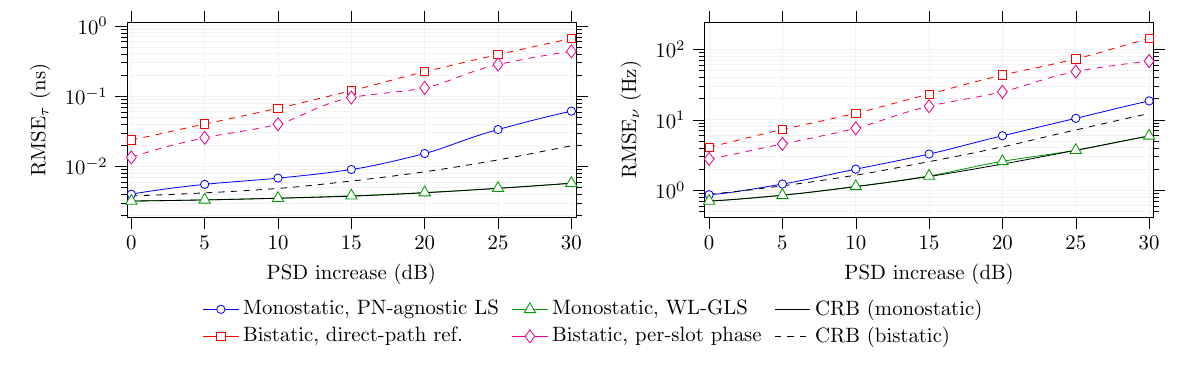}
\vspace{-2ex}
\caption{Average $\mathrm{RMSE}_{\tau}$ (left) and $\mathrm{RMSE}_{\nu}$ (right) versus the increase $\Delta_{\mathrm{PN}}$ of the \ac{PN} \ac{PSD} with respect to the 3GPP model at $f_{\mathrm{c}} = 5.8$ GHz ($\beta = 0.9$, $\mathrm{SNR} = 50$ dB); monostatic (solid lines) and bistatic (dashed lines) scenarios and the bound \eqref{eq:FIM_pn} are considered.}
\label{fig:floor_pn}
\end{figure*}

\subsection{Performance analysis under IQ imbalance}\label{sec:results_iq}
In Fig. \ref{fig:floor_iq}, the \ac{RMSE} performance of the linear (i.e., \ac{HA}) \ac{LS} estimator and of the \ac{WL} estimator (see case 2) of Subsec. \ref{sec:est_model}) is shown versus the \ac{IRR} of the \ac{RX} \ac{IQ} demodulator for $\mathrm{SNR} = 50$ dB; the gain and phase imbalances range from $0.25$ dB and $2.5^{\circ}$ to $2$ dB and $20^{\circ}$, respectively. These results lead to the following conclusions:

1) The error floor of the linear estimator decreases as the \ac{IRR} increases and is accurately predicted by its \ac{MCRB}; for instance, at $\mathrm{IRR} = 25.6$ dB, it is approximately equal to $0.026$ ns and $21$ Hz for $\beta = 0.9$, and to $0.017$ ns and $14$ Hz for $\beta = 1$. Note that, since the employed pilot is random, the image term $\xi(\breve{\mathbf{X}};\tau,-\nu)$ does not generate a ghost target, but a diffuse interference.

2) The \ac{WL} estimator does not exhibit any error floor and achieves the \ac{CRB} for $\mathrm{IRR} \geq 20$ dB; for lower values of the \ac{IRR}, a small gap is observed (approximately $30\%$-$40\%$ on delay estimation at $\mathrm{IRR} = 13.5$ dB), since the image terms are stronger and their amplitudes have to be estimated too.

\subsection{Performance analysis under phase noise}\label{sec:results_pn}
In Fig. \ref{fig:floor_pn}, the \ac{RMSE} performance in the presence of \ac{PN} is shown for $\beta = 0.9$ and $\mathrm{SNR} = 50$ dB versus the increase $\Delta_{\mathrm{PN}}$ of the \ac{PSD} level with respect to the model of \cite[Sec. 6.1.11.2]{3gpp_tr38803} at $f_{\mathrm{c}} = 5.8$ GHz; here, $S_\phi(f)$ \eqref{eq:pn_psd} is replaced by $10^{\Delta_{\mathrm{PN}}/10}S_\phi(f)$ (i.e., $\Delta_{\mathrm{PN}}$ is added to the parameters $\{\mathrm{PSD}_{0,x}\}$ appearing in \eqref{eq:pn_comp}); since all the \ac{PSD} components are proportional to $f_{\mathrm{c}}^2$, the range $0 \leq \Delta_{\mathrm{PN}} \leq 30$ dB corresponds to carrier frequencies ranging from $5.8$ to $183$ GHz. Two different systems are considered:

1) a \emph{monostatic} system, where the \ac{PN}-agnostic \ac{LS} estimator is compared with the \ac{PN}-aware estimator (see case 3) of Subsec. \ref{sec:est_model});

2) a \emph{bistatic} system with independent \acp{LO}, in which: a) a direct path, $10$ dB stronger than a unit-amplitude echo, has zero Doppler shift and normalized delay $0.02$; b) the $L$ targets are generated according to \eqref{eq:delay_Dopplers_sim}, but with $\tau_0$ uniformly distributed over $[0.27\Tp, 0.33\Tp]$, so that they are well separated from the direct path; c) a \ac{CFO} $\Delta f_{\mathrm{c}}$, uniformly distributed over $[-1, 1]$ kHz, is independently generated in each trial; d) the \ac{SNR} refers to the target echoes only. The target parameters are expressed taking those of the direct path as a reference, so that $\Delta f_{\mathrm{c}}$ is canceled out (see comment 2) on \eqref{eq:r_hwi}), and the \ac{LS} estimator is compared with the \ac{CPE}-based estimator of Subsec. \ref{sec:est_reuse}.

The \ac{RMSE} predicted for the \ac{LS} estimator by \eqref{eq:B_pn} is not shown, since it is practically indistinguishable from the simulation results. These results show that:

1) In the monostatic case, \ac{PN} is negligible at $5.8$ GHz, since only the high-frequency floor of its \ac{PSD} affects the echo of a target at short range (see Subsec. \ref{sec:limits_pn}); as $\Delta_{\mathrm{PN}}$ increases, the \ac{RMSE} of the \ac{LS} estimator departs from the bound (e.g., $0.015$ versus $0.004$ ns and $5.9$ versus $2.4$ Hz at $\Delta_{\mathrm{PN}} = 20$ dB), whereas the \ac{PN}-aware estimator achieves it.

2) In the bistatic case, the \ac{TX} and \ac{RX} \acp{PN} do not cancel out, so that the \ac{RMSE} of the \ac{LS} estimator is $5$-$6$ times larger than the bound even at $5.8$ GHz; the \ac{CPE}-based estimator reduces it by a factor ranging from $1.3$ to $2$, but cannot achieve the bound, since the \ac{PN} varies within each sampling interval.

3) The accuracy of the first-order approximation adopted in Subsec. \ref{sec:limits_pn} and of the banded approximation for $\boldsymbol{\Gamma}$ (see Appendix \ref{app:deriv}) is assessed in Appendix \ref{app:supp}; our theoretical results are reliable as long as the \ac{RMS} value of the residual phase does not exceed a few tenths of a radian.

\subsection{Simultaneous impairments} \label{sec:results_ext}
\ac{PA} nonlinearity ($\mathrm{IBO} = 6$ dB), \ac{RX} \ac{IQ} imbalance ($\mathrm{IRR} = 25.6$ dB) and monostatic \ac{PN} ($\Delta_{\mathrm{PN}} = 20$ dB) are now considered both separately and simultaneously for $\beta = 0.9$ and $\mathrm{SNR} = 50$ dB. In Table \ref{tab:comb}, the \acp{RMSE} of the \ac{LS}, \ac{DPD}-based and \ac{WL} estimators are compared with those of a \ac{WL} \ac{DPD}-based estimator, in which the response $\boldsymbol{\xi}_{\mathrm{PA}}(\tau,\nu)$ of each target is complemented by its \ac{RX} image, i.e., by the response to $s_{\mathrm{PA}}^{\ast}(t)$ with Doppler shift $(-\nu)$. These results show that:

1) The error floors generated by the \ac{PA} and by \ac{IQ} imbalance approximately add in power (e.g., $\mathrm{RMSE}_{\tau} \cong 57$ ps in their simultaneous presence, versus $(49^2+24^2)^{1/2} \cong 54$ ps; see Appendix \ref{app:supp} for further details).

2) Each of the \ac{DPD}-based and \ac{WL} estimators removes the floor due to the impairment it accounts for only; the \ac{WL} \ac{DPD}-based estimator, instead, removes both floors.

3) If \ac{PN} is also present, the residual floor coincides with that due to \ac{PN} only and can be removed by combining the \ac{WL} \ac{DPD}-based model with the \ac{PN}-aware estimator.

\begin{table}
\caption{$\mathrm{RMSE}_{\tau}$ (ps) / $\mathrm{RMSE}_{\nu}$ (Hz) in the presence of separate and simultaneous impairments ($\beta = 0.9$, $\mathrm{SNR} = 50$ dB); the \ac{CRB} refers to ideal hardware.}
\label{tab:comb}
\centering
\renewcommand{\arraystretch}{1.1}
\setlength{\tabcolsep}{3pt}
\footnotesize
\begin{tabular}{lccccc}
\hline
\acp{HWI} & \ac{LS} & \ac{DPD} & WL & WL-\ac{DPD} & \ac{CRB} \\
\hline
None & $3.0/0.56$ & $3.0/0.56$ & $3.0/0.56$ & $3.0/0.56$ & $3.0/0.56$ \\
\ac{PA} & $49/7.0$ & $3.2/0.67$ & $49/7.5$ & $3.3/0.67$ & $3.0/0.56$ \\
\ac{IQ} & $24/20$ & $24/20$ & $3.5/0.57$ & $3.5/0.57$ & $3.0/0.56$ \\
\ac{PN} & $20/5.9$ & $20/5.9$ & $20/6.0$ & $20/3.0$ & $3.0/0.56$ \\
\ac{PA}+\ac{IQ} & $57/22$ & $24/19$ & $51/8.8$ & $3.5/0.65$ & $3.0/0.56$ \\
\ac{PA}+\ac{IQ}+\ac{PN} & $58/19$ & $30/17$ & $53/10$ & $20/2.7$ & $3.0/0.56$ \\
\hline
\end{tabular}
\end{table}

\section{Conclusions}\label{sec:conclusions}
In this manuscript, the sensing performance of single-antenna \ac{SETFS} transceivers in the presence of \acp{HWI} has been investigated by developing an \ac{HI} model, the related bounds, \ac{HI} estimators, two hardware reuse strategies and a pilot design. Our numerical results have shown that: a) the \ac{GLS} estimator achieves the \ac{CRB}; b) the \ac{MCRB} accurately predicts the floors due to the \ac{PA} and to \ac{IQ} imbalance, which add in power and are removed by the \ac{DPD}-based and \ac{WL} estimators; c) the \ac{PAPR} penalty of random \ac{SETFS} symbols is substantially reduced by the proposed pilot design; d) \ac{PN} is relevant mainly in bistatic links. Future work will concern symbol-level precoding, multiple-antenna transceivers and \acp{PA} with memory.

\appendices
\section{Mean Power Profile, PAPR and Amplifier Distortion of SETFS}\label{app:papr}

In this appendix, the statistical properties of the \ac{SETFS} signal relevant to \ac{PA} distortion are analyzed. To begin, the signal \eqref{eq:s_t} is rewritten as $s(t;\mathbf{C}) = \boldsymbol{\varphi}^T(t)\,\mathbf{x}_{\mathrm{e}}$, where $\mathbf{x}_{\mathrm{e}}$ collects the elements $\{x_{k,i}\}$ of the cyclically extended \ac{TF} matrix and $\boldsymbol{\varphi}(t)$ the corresponding waveforms $\{p(t-i\Tp)\exp(j2\pi f_k(t-i\Tp))\}$. If the channel symbols transmitted on the active \ac{DD} bins (i.e., the elements of $\mathbf{C}$ associated with $\mathcal{D}_{\mathrm{a}}$; see Subsec. \ref{sec:model_tx}) are \ac{iid} zero-mean random variables with unit average energy, the covariance matrix of $\mathbf{x} \triangleq \mathrm{vec}(\mathbf{X})$ is (see \eqref{eq:X})
\begin{equation}
    \mathbf{R}_x \triangleq \mathrm{E}\bigl\{\mathbf{x}\mathbf{x}^H\bigr\} = \boldsymbol{\Psi}\,\mathrm{diag}(\mathbf{m})\,\boldsymbol{\Psi}^H \text{,}
    \label{eq:Rx}
\end{equation}
where $\boldsymbol{\Psi}$ is the matrix defined in Sec.\ \ref{sec:precoding} (so that $\mathbf{x} = \boldsymbol{\Psi}\,\mathrm{vec}(\mathbf{C})$) and $\mathbf{m}$ is the $MN$-dimensional binary vector whose elements are equal to $1$ ($0$) if associated with an active (unused) \ac{DD} bin, and are ordered as those of $\mathrm{vec}(\mathbf{C})$; the covariance matrix $\mathbf{R}_{x,\mathrm{e}}$ of $\mathbf{x}_{\mathrm{e}}$ is obtained by replicating the rows and columns of $\mathbf{R}_x$ associated with the cyclic extensions. Then, the mean power profile of a \ac{SETFS} symbol is
\begin{equation}
    \bar{P}(t) \triangleq \mathrm{E}\bigl\{|s(t;\mathbf{C})|^2\bigr\} = \boldsymbol{\varphi}^T(t)\,\mathbf{R}_{x,\mathrm{e}}\,\boldsymbol{\varphi}^{\ast}(t) \text{.}
    \label{eq:Pbar}
\end{equation}

Based on the last result, the following comments can be made:

1) Since the rows of $\mathbf{F}_{M,\bFD}$ and $\mathbf{F}_{N,\bTD}$ have unit norm, the diagonal elements of $\mathbf{R}_x$ are equal to the fraction of active bins, i.e., all the \ac{TF} samples have the same mean power, independently of the selected compression factors. However, such samples are correlated; in particular, the matrix $\mathbf{F}_{X,\beta}\mathbf{F}_{X,\beta}^H$ (with $X=M$ or $N$) is Toeplitz, its elements being $\sum_{p=0}^{X-1}\exp\bigl(-j2\pi p(q-q^{\prime})\beta/X\bigr)/X$, and its symbol converges, as $X\to\infty$, to $1/\beta$ on an interval of measure $2\pi\beta$ and to zero elsewhere. Consequently, as $X$ increases, approximately $\beta X$ of its eigenvalues approach $1/\beta$ and the remaining ones approach zero. The convergence to this asymptotic eigenstructure depends on the structure of the fractional \ac{DFT} for a rational compression factor $\beta = a/b$ ($a$ and $b$ being \emph{coprime} integers); in fact, in this case, a \ac{SEFDM} signal (i.e., the 1D counterpart of \ac{SETFS}) can be decomposed into the sum of $b$ interleaved and frequency-shifted \ac{OFDM} signals \cite[Theorem 1]{clegg_practical_2012}, so that the eigenstructure of $\mathbf{F}_{X,\beta}\mathbf{F}_{X,\beta}^H$ approaches its asymptotic form already for small values of $X$ if $b$ is small.

2) If the correlation of the \ac{TF} samples is neglected (i.e., $\mathbf{R}_{x,\mathrm{e}}$ is replaced by an identity matrix), \eqref{eq:Pbar} reduces to $\bar{P}_{\mathrm{w}}(t) = M_{\mathrm{e}}\sum_{i}|p(t-i\Tp)|^2$, where $M_{\mathrm{e}}$ is the number of transmitted subbands; then, the Poisson summation formula yields
\begin{equation}
    \bar{P}_{\mathrm{w}}(t) = \frac{M_{\mathrm{e}}}{\Tp}\sum_{n=-\infty}^{+\infty} \Pi\Bigl(\frac{n}{\Tp}\Bigr)\exp\Bigl(j2\pi\frac{nt}{\Tp}\Bigr) \text{,}
    \label{eq:Pbar_poisson}
\end{equation}
where $\Pi(f) \triangleq \int_{-\infty}^{+\infty}P(\nu)P^{\ast}(\nu-f)\,d\nu$ is the Fourier transform of $|p(t)|^2$, $P(f)$ being the Fourier transform of $p(t)$. Since $\Pi(f)$ vanishes for $|f| \geq (1+\alpha)/T_{\mathrm{s}}$ and $1/\Tp = \bTD/T_{\mathrm{s}}$, the first harmonic of the ripple, which is very small for $\bTD = 1$ (it originates from the roll-off region only), increases as $\bTD$ decreases.

3) The ripple of $\bar{P}(t)$ originates from three sources, namely the suppressed \ac{DD} bins (which generate a ripple also in \ac{OTFS}), the periodicity $\Tp \neq T_{\mathrm{s}}$ described by \eqref{eq:Pbar_poisson} and the correlation of the \ac{TF} samples. The relevance of the last two mechanisms can be assessed by comparing \eqref{eq:Pbar} with \eqref{eq:Pbar_poisson} (see Sec.\ \ref{sec:results}).

The \ac{PAPR} \ac{CCDF} can be approximated by modeling the samples of $s(t;\mathbf{C})$ as independent circularly-symmetric Gaussian random variables with variances $\{\bar{P}(t_i)\}$; this leads to (see \cite{vannee_reducing_1998}, where the same approximation is proposed for \ac{OFDM}, whose samples have the same variance)
\begin{equation}
    \Pr\{\mathrm{PAPR} > \gamma\} \cong 1 - \prod_{i=0}^{K-1}\Bigl[1-\exp\Bigl(-\gamma\,\frac{\bar{P}_{\mathrm{m}}}{\bar{P}(t_i)}\Bigr)\Bigr] \text{,}
    \label{eq:papr_ccdf}
\end{equation}
where $\bar{P}_{\mathrm{m}}$ is the time average of $\bar{P}(t)$ over the symbol interval, $\{t_i\}$ are $K$ instants uniformly spaced over the symbol interval (i.e., $t_i \triangleq t_{\mathrm{b}} + iT_{\mathrm{sym}}/K$, with $i = 0, 1, \ldots, K-1$, where $t_{\mathrm{b}}$ is the beginning of the symbol interval, \ac{CP} included, and $T_{\mathrm{sym}} \triangleq (N+N_{\mathrm{cp}})\Tp$ is its duration) and $K$ is the number of equivalent independent samples, which accounts for oversampling. The same Gaussian model can be exploited to predict the \ac{SDR} \eqref{eq:sdr_ibo}. In fact, if the \ac{TX} \ac{IQ} imbalance is neglected (so that $u(t) = s(t;\mathbf{C})$) and the \ac{AMPM} conversion of the \ac{PA} is also neglected, the operator $\mathcal{A}(\cdot)$ is fully described by the \ac{AMAM} characteristic $g(\cdot)$ of the amplifier, i.e., by the function mapping the envelope $\varrho$ of its input into the envelope $g(\varrho)$ of its output (e.g., $g(\varrho) = \varrho/[1+(\varrho/A_{\mathrm{sat}})^{2p_{\mathrm{R}}}]^{1/(2p_{\mathrm{R}})}$ for the model of \cite{rapp_effects_1991}, $p_{\mathrm{R}}$ being its smoothness factor). Then, if the envelope of $s(t_i;\mathbf{C})$ is modeled as a Rayleigh random variable $\varrho_i$ with $\mathrm{E}\{\varrho_i^2\} = \bar{P}(t_i)$, and the expectations appearing in the definitions of $\kappa_{\mathrm{B}}$ (see the line after \eqref{eq:bussgang}) and of the \ac{SDR} \eqref{eq:sdr_ibo} are evaluated by averaging over the $K$ instants $\{t_i\}$, the Bussgang gain and the \ac{SDR} are given by $\kappa_{\mathrm{B}} = \sum_i \mathrm{E}\{g(\varrho_i)\varrho_i\}/\sum_i\bar{P}(t_i)$ and
\begin{equation}
\mathrm{SDR} = \frac{\kappa_{\mathrm{B}}^2\sum_i\bar{P}(t_i)}{\sum_i\mathrm{E}\{g^2(\varrho_i)\} - \kappa_{\mathrm{B}}^2\sum_i\bar{P}(t_i)} \text{,}
\label{eq:sdr_model}
\end{equation}
respectively.

Note that:

1) The parameter $K$ appearing in the RHS of \eqref{eq:papr_ccdf} depends on the oversampling of $s(t;\mathbf{C})$, but not on the compression factors; therefore, it can be evaluated by fitting the \ac{CCDF} of \ac{OTFS} ($\beta = 1$) and then used for any $\beta$.

2) Unlike \eqref{eq:papr_ccdf}, the \ac{SDR} \eqref{eq:sdr_model} does not contain any free parameter.

3) The \ac{PAPR} increase and the \ac{SDR} loss originate from the ripple of $\bar{P}(t)$; therefore, they can be mitigated by a precoder making $\bar{P}(t)$ (approximately) constant, i.e., by a proper shaping of the covariance matrix \eqref{eq:Rx} (see Sec.\ \ref{sec:precoding}).

The accuracy of \eqref{eq:papr_ccdf} and \eqref{eq:sdr_model} is assessed in Fig. \ref{fig:papr}, which refers to the parameters of Sec.\ \ref{sec:results}.

\section{Supplementary Derivations for Sections \ref{sec:model}--\ref{sec:est}}\label{app:deriv}
In this appendix, some derivations and expressions omitted in Secs.\ \ref{sec:model}--\ref{sec:est} are provided.

\emph{Properties of the noise correlation matrix}: the matrix $\boldsymbol{\Sigma}_w$ (see \eqref{eq:Sigma_w}) has the following properties: a) it is Hermitian and block-Toeplitz, its $(\tilde{n},\tilde{n}^{\prime})$th block being the $M\times M$ matrix collecting the normalized correlations between the noise samples acquired at the instants $t_{\tilde{n}}$ and $t_{\tilde{n}^{\prime}}$ (see \eqref{eq:fb}); b) its blocks are tridiagonal, since $\chi_p(\Delta,\varphi)$ is negligible for $|\varphi| \geq 2F$ (the bandwidth of $p(t)$ being smaller than $2F$; see comment 3) on \eqref{eq:xi}--\eqref{eq:chi}); c) it is a band matrix, since its non-zero blocks are those associated with $|\tilde{n}-\tilde{n}^{\prime}| \leq Q_{\mathrm{p}}$ ($Q_{\mathrm{p}}$ has been defined in the same comment), since $p(t)$ is truncated to an interval of duration $2L_{\mathrm{p}}T_{\mathrm{s}}$; d) it differs from the identity matrix even in the case of \ac{OTFS} (i.e., for $\bTD = \bFD = 1$), because of the spectral overlap of adjacent subbands in the roll-off region (so that $\chi_p(0,\pm F) \neq 0$ for $\alpha > 0$), and the correlation of the noise samples increases if $\bTD<1$, since in this case also $\chi_p(\tilde{m}\Tp,0) \neq 0$ for $\tilde{m}\neq 0$ (i.e., the noise samples acquired at different instants are correlated).

\emph{Offline cost of the pilot design}: the cost of Algorithm \ref{alg:pilot} is dominated by the computation of $\mathbf{B}_{\mathrm{p}}$, which requires $\mathcal{O}((MN+N_{\mathrm{s}})N_{\mathrm{u}}^2 + N_{\mathrm{u}}^3)$ operations, and by the $N_{\mathrm{rs}}N_{\mathrm{it}}$ iterations, each requiring approximately $2N_{\mathrm{u}}(MN+N_{\mathrm{s}})$ complex multiplications.

\begin{table}
\caption{Complexity order of the considered estimators ($Q_{\mathrm{p}} = \lceil 2L_{\mathrm{p}}T_{\mathrm{s}}/\Tp\rceil$, i.e., $Q_{\mathrm{p}} = 18$ for $\beta = 0.9$, and $b = M(Q_{\mathrm{p}}+1)$); the initialization is common to all methods (periodogram).}
\label{tab:cplx}
\centering
\renewcommand{\arraystretch}{1.1}
\footnotesize
\begin{tabular}{ll}
\hline
Operation & Order \\
\hline
\ac{2D} periodogram (common initialization) & $MN\log_2(MN)$ \\
\ac{NESCA} (iteration) & $LMN$ \\
\ac{LS} (iteration) & $Q_{\mathrm{p}}LMN$ \\
\ac{GLS} (additional, per iteration) & $Q_{\mathrm{p}}M^2N$ \\
\ac{WL} (iteration) & $Q_{\mathrm{p}}LMN$ \\
\ac{DPD}-based (iteration) & $QL_{\mathrm{p}}LMN$ \\
\ac{PN}-aware (factorization of $\boldsymbol{\Gamma}$) & $(MN)^3$ \\
\ac{PN}-aware (band, $b_{\Gamma} = b/2$) & $M^3NQ_{\mathrm{p}}^2$ \\
\hline
\end{tabular}
\end{table}

\emph{Complexity of the \ac{DPD}-based estimator}: its complexity is dominated by the evaluation of $\boldsymbol{\xi}_{\mathrm{PA}}$ and of its two derivatives, i.e., by three \acp{DFT} of length $N_{\mathrm{f}}$ (the number of acquired samples of $s_{\mathrm{PA}}(t)$, after zero-padding) and by three evaluations of \eqref{eq:fb} at the rate $Q/T_{\mathrm{s}}$, each requiring $MN$ inner products of length $2L_{\mathrm{p}}Q$.

\emph{Matrices appearing in the \ac{MCRB} \eqref{eq:MCRB}}: they are given by
\begin{equation}
    \mathbf{A} \triangleq -2\,\Re\bigl\{\bar{\mathbf{D}}^H\mathbf{W}\bar{\mathbf{D}}\bigr\} + 2\,\Re\bigl\{\mathbf{E}\bigr\} \text{,}
    \label{eq:A_mcrb}
\end{equation}
\begin{equation}
    \mathbf{B} \triangleq 2\sigma_w^2\,\Re\bigl\{\bar{\mathbf{D}}^H\mathbf{W}\boldsymbol{\Sigma}_w\mathbf{W}\bar{\mathbf{D}}\bigr\} \text{,}
    \label{eq:B_mcrb}
\end{equation}
where $\mathbf{E} \triangleq [\varepsilon_{p,q}]$ is the matrix whose $(p,q)$th element is
\begin{equation}
    \varepsilon_{p,q} \triangleq \left(\frac{\partial^2\bar{\boldsymbol{\mu}}(\boldsymbol{\eta}_0)}{\partial\eta_p\,\partial\eta_q}\right)^H\mathbf{W}\,\mathbf{e}_0 \text{,}
    \label{eq:E_mcrb}
\end{equation}
with $\mathbf{e}_0 \triangleq \boldsymbol{\mu}_{\mathrm{t}}-\bar{\boldsymbol{\mu}}(\boldsymbol{\eta}_0)$; the second-order derivatives appearing in \eqref{eq:E_mcrb} can be computed by differentiating \eqref{eq:dxi_dtau} and \eqref{eq:dxi_dnu}.

\emph{Complexity of the \ac{PN}-aware estimator}: since, unlike $\boldsymbol{\Sigma}_w$, the matrices $\mathbf{C}_v$ and $\mathbf{P}_v$ are not sparse, the complexity of the \ac{PN}-aware estimator (see case 3) of Subsec. \ref{sec:est_model}) is dominated by the factorization of $\boldsymbol{\Gamma}$, which requires approximately $(2MN)^3/3$ multiplications, and by the evaluation of \eqref{eq:Cv_Pv}. This cost can be reduced by exploiting the following properties: 1) The matrix $\boldsymbol{\Gamma}$ \eqref{eq:Gamma_aug} needs to be factorized only once for all the Newton iterations and, if a fixed pilot is employed, can be precomputed for a set of delay bins. 2) In a \emph{monostatic system}, the \ac{PN} contribution is dominated by the high-frequency floor of the \ac{PSD} (see comment 1) of Subsec. \ref{sec:limits_pn}), so that the elements of $\mathbf{C}_v$ and $\mathbf{P}_v$ far from the main diagonal are negligible, although these matrices are not low-rank. If they are multiplied element-wise by a triangular window of half-width $b_{\Gamma}$ (which preserves the positive definiteness of $\boldsymbol{\Gamma}$) and the elements of $\mathbf{r}$ and $\mathbf{r}^{\ast}$ are interleaved, $\boldsymbol{\Gamma}$ becomes a band matrix, whose factorization requires approximately $4MNb_{\Gamma}^2$ multiplications; since $b_{\Gamma}$ can be of the order of the bandwidth $M(Q_{\mathrm{p}}+1)$ of $\mathbf{L}_w$, the last cost grows linearly with $N$.

\emph{Phase-noise \ac{PSD}}: the contribution of the $x$th component of \eqref{eq:pn_psd}, with $x\in\{\mathrm{REF},\mathrm{PLL},(\mathrm{VCO},2),(\mathrm{VCO},3)\}$, is \cite[Sec. 6.1.11.2]{3gpp_tr38803}
\begin{equation}
    S_x(f) = 10^{\mathrm{PSD}_{0,x}/10}\,\frac{1+(|f|/f_{\mathrm{z},x})^{k_x}}{1+|f|^{k_x}} \text{,}
    \label{eq:pn_comp}
\end{equation}
with $\mathrm{PSD}_{0,x} \triangleq \mathrm{FOM}_x + 20\log_{10}f_{\mathrm{c}} - 10\log_{10}(P_x/1\,\mathrm{mW})$; moreover, $\mathrm{FOM}_x$, $f_{\mathrm{z},x}$, $k_x$ and $P_x$ denote the \ac{FOM}, the zero frequency, the slope and the power consumption of the $x$th component, respectively, and $f_{\mathrm{c}}$ is the carrier frequency.

\emph{Derivatives of the \ac{HI} response}: from \eqref{eq:xi} it is easily inferred that
\begin{multline}
    \frac{\partial\xi_{\tilde{k},\tilde{n}}}{\partial\tau} = \exp(j2\pi\nu\tilde{n}\Tp)\sum_{k\in\mathcal{K}_{\mathrm{e}}}\sum_{i\in\mathcal{I}_{\mathrm{e}}} x_{k,i} \\
    \cdot\exp(-j2\pi f_k\Delta_{i,\tilde{n}}(\tau))\Bigl[\chi_p^{(\Delta)}\bigl(\Delta_{i,\tilde{n}}(\tau),\varphi_{k,\tilde{k}}\bigr) \\
    - j2\pi f_k\,\chi_p\bigl(\Delta_{i,\tilde{n}}(\tau),\varphi_{k,\tilde{k}}\bigr)\Bigr]
    \label{eq:dxi_dtau}
\end{multline}
and
\begin{multline}
    \frac{\partial\xi_{\tilde{k},\tilde{n}}}{\partial\nu} = j2\pi\tilde{n}\Tp\,\xi_{\tilde{k},\tilde{n}} + \exp(j2\pi\nu\tilde{n}\Tp)\sum_{k\in\mathcal{K}_{\mathrm{e}}}\sum_{i\in\mathcal{I}_{\mathrm{e}}} x_{k,i} \\
    \cdot\exp(-j2\pi f_k\Delta_{i,\tilde{n}}(\tau))\,\chi_p^{(\varphi)}\bigl(\Delta_{i,\tilde{n}}(\tau),\varphi_{k,\tilde{k}}\bigr) \text{,}
    \label{eq:dxi_dnu}
\end{multline}
where $\varphi_{k,\tilde{k}} \triangleq (k-\tilde{k})F+\nu$, and $\chi_p^{(\Delta)}(\Delta,\varphi)$ and $\chi_p^{(\varphi)}(\Delta,\varphi)$ are the partial derivatives of $\chi_p(\Delta,\varphi)$ \eqref{eq:chi} with respect to $\Delta$ and $\varphi$, respectively; these are obtained by replacing $p(u-\Delta)$ with $-\dot{p}(u-\Delta)$ and with $j2\pi u\,p(u-\Delta)$, respectively, in the integrand of \eqref{eq:chi}, $\dot{p}(t)$ denoting the first derivative of $p(t)$.

\emph{Mismatch of the element-wise model}: a first-order expansion of \eqref{eq:g_kernel} yields $g_{\tau,\nu}[m,q] \cong g_{0,0}[m,q] + \tau\,\dot{g}^{(\tau)}[m,q] + \nu\,\dot{g}^{(\nu)}[m,q]$, with $\dot{g}^{(\tau)}[m,q] = \chi_p^{(\Delta)}(q\Tp,mF) - j2\pi mF\,\chi_p(q\Tp,mF)$ and $\dot{g}^{(\nu)}[m,q] = \chi_p^{(\varphi)}(q\Tp,mF)$, where $\chi_p^{(\Delta)}(\cdot,\cdot)$ and $\chi_p^{(\varphi)}(\cdot,\cdot)$ denote the partial derivatives of $\chi_p(\cdot,\cdot)$ with respect to its first and second argument, respectively (see above). Since these kernels are not proportional to $g_{0,0}[m,q]$ (for instance, $\chi_p^{(\Delta)}(\Delta,0)$ is an odd function of $\Delta$, whereas $\chi_p(\Delta,0)$ is even), the energy of the mismatch between the actual response \eqref{eq:xi_conv} and the element-wise model grows quadratically with $\tau/T_{\mathrm{s}}$ and $\nu T_{\mathrm{s}}$ for small values of these quantities. This proves the result stated in comment 2) of Subsec. \ref{sec:model_exact}.

\emph{Covariance of the residual phase}: the elements of the matrix $\mathbf{K}_{l,m}$ (see the text following \eqref{eq:Cv_Pv}) can be expressed in terms of the \emph{structure function} of the \ac{PN}, defined as
\begin{multline}
    D_\phi(u) \triangleq \mathrm{E}\bigl\{[\phi(t+u)-\phi(t)]^2\bigr\} \\
    = 2\int_{-\infty}^{+\infty}S_\phi(f)\,[1-\cos(2\pi f u)]\,df \text{;}
    \label{eq:struct_fun}
\end{multline}
here, $\phi(t)$ represents $\phi_{\mathrm{T}}(t)$ or $\phi_{\mathrm{R}}(t)$, whose \ac{PSD} $S_\phi(f)$ is expressed by \eqref{eq:pn_psd}. Note that $D_\phi(u)$, unlike the autocorrelation function of $\phi(t)$, is finite even if $S_\phi(f)$ is very large at low frequencies. Then, in a \emph{monostatic} system ($\phi_{\mathrm{R}}(t) = \phi_{\mathrm{T}}(t) = \phi(t)$), the elements of $\mathbf{K}_{l,m} \triangleq [k_{l,m}(t,t^{\prime})]$ are evaluated as
\begin{multline}
    k_{l,m}(t,t^{\prime}) = \frac{1}{2}\bigl[D_\phi(u-\tau_l) + D_\phi(u+\tau_m) \\
    - D_\phi(u-\tau_l+\tau_m) - D_\phi(u)\bigr] \text{,}
    \label{eq:K_mono}
\end{multline}
with $u \triangleq t-t^{\prime}$; in a \emph{bistatic} system, instead, the \ac{TX} and \ac{RX} \acp{PN} are independent and, after referring them to the center $t_{\mathrm{c}}$ of the observation interval (a common phase rotation being absorbed by the amplitudes $\{A_l\}$), \eqref{eq:K_mono} is replaced by
\begin{equation}
    k_{l,m}(t,t^{\prime}) = c_{\mathrm{T}}(t-\tau_l,\,t^{\prime}-\tau_m) + c_{\mathrm{R}}(t,t^{\prime}) \text{,}
    \label{eq:K_bist}
\end{equation}
where $c_x(t,t^{\prime}) \triangleq \frac{1}{2}\bigl[D_{\phi_x}(t-t_{\mathrm{c}}) + D_{\phi_x}(t^{\prime}-t_{\mathrm{c}}) - D_{\phi_x}(t-t^{\prime})\bigr]$ for $x\in\{\mathrm{T},\mathrm{R}\}$.

\section{Accuracy of the First-Order Phase-Noise Model and Additivity of the Error Floors}\label{app:supp}
In this appendix, the accuracy of the first-order \ac{PN} model of Subsec. \ref{sec:limits_pn} is assessed and the additivity of the error floors observed in Subsec. \ref{sec:results_ext} is justified.

\emph{Accuracy of the first-order phase-noise model}: The accuracy of the approximation $\exp(j\psi_l(t)) \cong 1+j\psi_l(t)$ has been assessed by evaluating the \ac{RMS} value $\sigma_{\psi}$ of the residual phase over the processed interval (referred, in the bistatic case, to the center of the frame) and the normalized energy $\epsilon$ of the error affecting the first-order \ac{PN} contribution to $\mathbf{R}$. As $\Delta_{\mathrm{PN}}$ increases from $0$ to $30$ dB, $\sigma_{\psi}$ increases from $1.5$ to $47$ mrad (from $9.2$ to $285$ mrad) in the monostatic (bistatic) case, and $\epsilon$ ranges from $0.6\,\sigma_{\psi}^2$ to $0.8\,\sigma_{\psi}^2$, consistently with the value $3\sigma_{\psi}^2/4$ expected for the second-order term of the expansion of $\exp(j\psi_l(t))$ if $\psi_l(t)$ is Gaussian; moreover, the \ac{RMSE} of the \ac{LS} estimator evaluated in the presence of the exact phase rotation differs from that predicted by \eqref{eq:B_pn} by less than $12\%$. Therefore, our theoretical results are reliable as long as $\sigma_{\psi}$ does not exceed a few tenths of a radian. Finally, in the monostatic case, the banded approximation of $\boldsymbol{\Gamma}$ with $b_{\Gamma} = b/2$ (see comment 1) of Subsec. \ref{sec:est_wave}), which reduces the cost of its factorization by a factor of approximately $8$, increases $\mathrm{RMSE}_{\nu}$ by less than $3\%$ and $\mathrm{RMSE}_{\tau}$ by $16\%$ ($45\%$) for $\Delta_{\mathrm{PN}} = 20$ ($30$) dB, the latter remaining $4$ ($6$) times smaller than that of the \ac{LS} estimator.

\emph{Additivity of the error floors}: the error floors generated by the \ac{PA} and by \ac{IQ} imbalance approximately add in power (see Table \ref{tab:comb}); this behavior can be justified as follows. Based on a first-order expansion of \eqref{eq:psi0}, the bias $\boldsymbol{\theta}_0-\boldsymbol{\theta}$ appearing in \eqref{eq:mse_mcrb} depends linearly on the residual $\mathbf{e}_0$ (see \eqref{eq:E_mcrb}), which, in turn, is approximately the sum of the residuals due to each impairment if these are small; moreover, the residuals generated by the \ac{PA} distortion and by the \ac{RX} image are uncorrelated when a random pilot is employed, since the former depends on $s(t;\mathbf{C})$, whereas the latter depends on $s^{\ast}(t;\mathbf{C})$ and is affected by an opposite Doppler shift. Consequently, the \acp{MCRB} evaluated for each impairment can be combined in power to predict the overall floor as long as the impairments are weak and their contributions are uncorrelated; note, however, that this rule has been verified for the considered scenario only and may not hold if the pilot is deterministic or if strong impairments are present.

\bibliographystyle{IEEEtran}
\bibliography{IEEEabrv,refs_hwi}

\end{document}